\documentclass[aip,jcp,11pt,amsmath,amssymb]{revtex4-2}
\usepackage{jpcrd2}
\usepackage{textcomp}
\usepackage{booktabs}
\usepackage{ragged2e}
\usepackage{graphicx}
\usepackage[colorlinks=true,linkcolor=blue,citecolor=blue,urlcolor=blue]{hyperref}

\renewcommand{\cp}{\ensuremath{c_p}}
\newcommand{\cv}{\ensuremath{c_v}}
\newcommand{\kgf}{kgf\,cm\ensuremath{^{-2}}}
\newcommand{\degC}{\,\textdegree C}
\newcommand{\dataset}[1]{\nolinkurl{#1}}% typewriter; may break after ':'
\makeatletter\g@addto@macro\@arrayparboxrestore{\RaggedRight\let\\\tabularnewline}\makeatother
\makeatletter\g@addto@macro\@floatboxreset{\linespread{1}\selectfont}\makeatother
\newcommand{\RevNvalues}{8{,}604}
\newcommand{\RevNsets}{72}
\newcommand{\RevA}{4{,}331}

\newcommand{\RevD}{699}

\newcommand{\RevMeasured}{7{,}905}

\begin{document}

\title{Soviet laboratories and the thermodynamics of water, 1953--1984:\\
a laboratory-by-laboratory review of the printed record}

\author{J. Michael Brown}
\email{jmbrown5@uw.edu}
\affiliation{Department of Earth and Space Sciences, University of Washington, Seattle, WA 98195, USA}

\date{\today}

\begin{abstract}
Between 1953 and 1984 Soviet laboratories published thousands of values for the thermodynamic
properties of water and steam. They reached later formulations, including IAPWS-95, through
two compilations that copied the tables without their method sections. This review returns to the
original papers, laboratory by laboratory. It separates measured values from smoothed, derived and
reprinted ones, identifies the points suitable for reference-level evaluation, and corrects values
where the papers document a flaw. Every table was transcribed from the page images into a
public database that records each value's source locator, method, stated uncertainty, assessment
and correction. The flow-calorimeter isobaric heat capacities of the All-Union
Thermal Engineering Institute (VTI) and Rivkin's near-critical piezometer densities are reliable at
0.2--0.6\,\% and 0.04--0.05\,\%. At the Moscow Power Engineering Institute (MEI) the densities from
1959 on are reliable and the steam enthalpies usable with an offset per paper, but the flow-calorimeter
heat capacities deviate from IAPWS-95 by 1.6--1.9\,\% rms.
The Dagestan isochoric heat capacities carry an unidentified pressure-dependent error reaching
$-8$\,\% in the compressed liquid. The review identifies author corrections the compilations missed,
unrecorded water properties in the calorimeter reductions, and 3{,}872 differences between the prints
and the compilers' copies. Documented errors are corrected; errors whose source is known but
whose size is not are represented by nuisance parameters with priors from each method's error budget.
The \RevNsets\ data sets hold \RevNvalues\ values: \RevMeasured\ measurements, of which \RevA\ are
suitable for reference-level evaluation, and \RevD\ reprints, compilers' copies or derived values.
\end{abstract}


\maketitle

\hypersetup{linkcolor=black}
\tableofcontents
\listoftables
\hypersetup{linkcolor=blue}
\newpage

% ===========================================================================
\section{Introduction}
\label{sec:intro}

Soviet measurements of the properties of water and steam from 1953 to 1984
are extensive. They cover the critical
region, compressed liquid mostly to 1{,}000\,\kgf  (98.1\,MPa), steam to 900\,\textdegree C and
superheated liquid. Most reached the international community through the compilation of Sato \emph{et al.}\cite{Sato1991} and the
data files behind the IAPWS-95 formulation of Wagner and Pru{\ss}\cite{WagnerPruss2002}.
Both copied the tables but not the method sections, and therefore lost much of what the original papers say about the numbers.
This includes the sources and sizes of the measurement uncertainties, which printed values were measured and which
were derived, smoothed or reprinted, which auxiliary water properties entered the calorimetric reductions, and what corrections
and errata the authors published.

This paper reviews that record laboratory by laboratory and assesses
which values are appropriate for reference-level evaluations of the properties of
water. Where the original papers document a flaw, the printed values are corrected, using the authors' re-reductions and errata,
re-reduction of the calorimetric data with modern auxiliary water properties, and conversion of
temperatures and heat capacities to ITS-90 (Sec.~\ref{sec:nuisances}). Because each correction is based on the
authors' published method and is stated with its evidence, the corrected values are a better
statement of the measurements than the original tables.

The current assessment relies in part on comparison with IAPWS-95. Although IAPWS-95 was fitted to many of these data, the comparison is less circular than it may seem.
Being one thermodynamic surface representing densities, heat capacities, speeds of sound, enthalpies and phase-equilibrium data from many laboratories, systematic errors that differ between groups and methods are balanced against
one another.  A data set that departs from IAPWS-95 consistently, and well beyond its stated uncertainty,
departs from the weighted consensus of the other laboratories and methods. The comparison is weakest where one group's data dominated the fit, as in parts of the critical region. 
There the assessment is also based on internal consistency and the authors' own statements.

Section~\ref{sec:sources} describes
the sources and the assessment categories, and Sec.~\ref{sec:setting} the
institutional and international setting. Sections~\ref{sec:vti-cp}--\ref{sec:other}
treat the laboratories in turn. Section~\ref{sec:cross} draws together what cuts
across them. The assessment of every data set is tabulated in Appendix~\ref{app:status}, and cited
work that is not a candidate for reference use is listed in Appendix~\ref{app:notused}.

% ===========================================================================
\section{Sources, conventions and assessment}
\label{sec:sources}

Every statement about a data set is derived from a newly translated reading of the original source. Each table
was transcribed twice, independently, from high resolution page images of the sometimes defective source material and every difference was
resolved or listed as not recoverable from the print. 
For each paper the method (including the equations used in reduction of laboratory measurements),
the stated uncertainties, the temperature and pressure scales, the sample, the misprints, and a
measurement-by-measurement comparison with the compilers' copies are recorded. Method statements are quoted
verbatim, with an English gloss for Russian text. The tables of ten papers were checked only against the
English cover-to-cover translation (for Amirkhanov \emph{et al.}, the 1974 translation of the monograph):
Sheindlin and Gorbunova 1964\cite{SheindlinGorbunova1964}, Rivkin \emph{et al.} 1966\cite{Rivkin1966},
Kerimov 1968\cite{Kerimov1968}, Amirkhanov \emph{et al.} 1969\cite{Amirkhanov1969},
Zheleznyi 1969\cite{Zheleznyi1969}, Sirota \emph{et al.} 1970\cite{Sirota1970},
Tsederberg \emph{et al.} 1972\cite{Tsederberg1972}, Aleksandrov and Larkin 1974\cite{AlexandrovLarkin1974},
Mamedov 1979\cite{Mamedov1979}, and Erokhin and Kal'yanov 1980\cite{ErokhinKalyanov1980}. These tables were checked for internal consistency 
along each isobar, isotherm or isochore, and against the compilers' copies and IAPWS-95.
The few entries whose differences could not be resolved are kept as printed and flagged.

Transcriptions keep misprints as printed. 
A correction is recorded separately, with
its origin: \emph{author} (an erratum or re-reduction published by the authors),
\emph{compiler}, or \emph{present work} (a misprint established from the trend of neighboring values in the series, from the paper's own converted columns, or from its text).

Each value is assigned to one of five categories (Table~\ref{tab:categories}). The
assessment rests on the authors' own statements, on internal consistency, on
agreement among independent laboratories and methods, and on comparison with
IAPWS-95. 

\begin{table}[!htbp]
\centering
\caption{Assessment categories used in this paper.}
\label{tab:categories}
\begin{tabular}{p{0.06\linewidth}p{0.86\linewidth}}
\toprule
 & Meaning \\
\midrule
A & suitable for reference-level evaluation, with any correction stated in the text applied \\
C & comparison only: a systematic deviation beyond the stated uncertainty, an unknown reference state, or a provenance that cannot be checked against the print \\
D & not independent: smoothed, computed, reduced to round states, reprinted or duplicated \\
S & special state: two-phase, metastable, at a phase boundary, or affected by dispersion; usable only where that state is the subject \\
W & withdrawn, superseded or declared erroneous by the authors \\
\bottomrule
\end{tabular}
\end{table}

Where a paper identifies its temperature scale, the temperatures are converted from that scale. Many papers do not, and
because laboratories did not adopt IPTS-68 at once, a paper published in 1969 or later may still report IPTS-48
temperatures. 
Following the recommendation of Harvey,\cite{Harvey2026} the date of submission rather than the date of
publication is examined where no scale is named:
such papers are taken to be on IPTS-48 if submitted before 1968 or if
the work evidently predates the new scale. 
This assigns Chukanov and Skripov (1971)\cite{ChukanovSkripov1971}, Borzunov \emph{et al.} (1970, 1974)\cite{Borzunov1970,Borzunov1974}, and Novikov and Avdonin (1968)\cite{NovikovAvdonin1968} to the older scale.
Away from the critical region the choice does not matter, because IPTS-48
and IPTS-68 differ by at most 0.01\,K below 100\degC\ and by 0.04--0.08\,K between 200 and
500\degC, rising to 0.15\,K at 600\degC. Near the critical point and the heat-capacity maxima
even 0.08\,K is not negligible, and there the assignment of the scale adds to the uncertainty of the
state. All temperatures are converted to ITS-90 by the methods of Harvey\cite{Harvey2026}, including the
factor for heat capacities and other per-kelvin quantities (Sec.~\ref{sec:compilations}). Pressures in kgf\,cm$^{-2}$ (``ata''
when marked absolute) are converted at 0.0980665\,MPa, and bar at 0.1\,MPa; all pressures in the tables are given in MPa. The International Table
kilocalorie (4.1868\,kJ) is used unless the paper indicates otherwise. Soviet
designations of alloys and instruments are glossed at first use. Table~\ref{tab:symbols} lists the symbols for thermodynamic quantities.

\begin{table}[!htbp]
\centering
\caption{Symbols for thermodynamic quantities. Heat capacities, enthalpy and volume are specific (per unit mass). Where an author's symbol differs, it is given in the last column; $i$ and $u$ are kept where those authors' equations are quoted.}
\label{tab:symbols}
\small
\begin{tabular}{p{0.17\linewidth}p{0.45\linewidth}p{0.28\linewidth}}
\toprule
Symbol & Quantity & Authors' symbol \\
\midrule
$c_p$ & isobaric heat capacity & \\
$c_v$ & isochoric heat capacity & $C_v$ (Amirkhanov) \\
$c_p'$, $c_p''$; $c_v'$, $c_v''$ & values on the saturated-liquid and saturated-vapour lines & \\
$h$ & enthalpy & $i$ (MEI) \\
$v$, $\rho$ & specific volume, density ($\rho = 1/v$) & \\
$w$ & speed of sound & $u$ (Mamedov; Erokhin and Kal'yanov) \\
$p$, $p_s$ & pressure; vapour pressure (on the saturation line) & \\
$T$, $t$ & temperature in kelvin; Celsius temperature & \\
$\kappa_T$, $\kappa_S$ & isothermal and isentropic compressibility & \\
$(\partial T/\partial p)_S$ & isentropic temperature--pressure coefficient & \\
\bottomrule
\end{tabular}
\end{table}

In assessment of systematic error, a \emph{level} is a
common relative factor $1+b$ on the measured quantity of a data set or of a defined group of
its points (a paper, an isobar, an isotherm).
It is a signature of an error in a calibration or in an auxiliary property. 
 An \emph{offset} is a common additive shift, either in the assigned temperature or in the
measured value. Either may be constant over the group or, where the error is expected to
grow along it, linear in temperature or pressure about a reference state (for example, the
low-temperature error of the 1970 VTI apparatus, Sec.~\ref{sec:vti-cp}). Where such an error is
documented in a paper and its size can be computed, it is applied as a fixed \emph{correction}.
Where its source is known but its size is not, it is left as a \emph{nuisance}: a parameter to be
estimated together with an equation of state, shared by all points of the group. Each nuisance
carries a \emph{prior}, a Gaussian of zero mean whose width is the authors' stated systematic
error where they give one; the zero mean allows the nuisance to measure departures from the
corrected values. Table~\ref{tab:terms} collects these terms; the forms and the recommended priors are in Sec.~\ref{sec:nuisances}.

\begin{table}[!htbp]
\centering
\caption{Terms used for the database record and for the treatment of systematic error. $y$ is the measured quantity, $y_{\mathrm{pub}}$ its printed (or corrected) value.}
\label{tab:terms}
\small
\begin{tabular}{p{0.16\linewidth}p{0.42\linewidth}p{0.34\linewidth}}
\toprule
Term & Definition & Form or example \\
\midrule
Method record & The description of how a data set was measured and reduced: technique and apparatus, the observed quantities and the reduction equation, the printed quantity, the temperature and pressure scales, the auxiliary properties used (such as the water \cp\ of a flowmeter), and the authors' stated uncertainties & one per data set \\
Fixed correction & A documented change of known size, applied to the printed values before any fit; it has no free parameter & a misprint; an authors' re-reduction; a new flowmeter \cp; conversion to ITS-90 \\
Nuisance & A parameter for an error known to exist but of unknown size, estimated together with an equation of state and shared by all points of a data set or of a defined group (a paper, an isobar, an isotherm) & a level or an offset \\
Level & A common relative factor on the measured quantity; the signature of an error in a calibration or in an auxiliary property & constant: $y = y_{\mathrm{pub}}(1+b)$ \\
 & The same, growing along the group about a reference state & linear in $T$:\newline $y = y_{\mathrm{pub}}[1+b_0+b_1(T-T_0)/\Delta T]$;\newline or in $p$, with $(p-p_0)/\Delta p$;\newline $T_0$, $p_0$: reference state; $\Delta T$, $\Delta p$: fixed intervals, so that $b_1$ is the change of the level per interval (Sirota \emph{et al.} 1970: $T_0 = 30$\degC, $\Delta T = 10$\,K) \\
Offset & A common additive shift in the assigned state or in the measured value & temperature: $T_{\mathrm{pub}}+\beta$;\newline pressure: $p_{\mathrm{pub}}+\delta p$;\newline enthalpy: $h_{\mathrm{pub}}+h_0$ \\
Prior & A Gaussian on a nuisance, centred on zero, with a width equal to the authors' stated systematic error where they give one; the zero centre lets the nuisance measure departures from the corrected values & $b$: $0 \pm 0.4$\,\% (Sirota and Mal'tsev 1959) \\
\bottomrule
\end{tabular}
\end{table}

\paragraph{Relation to external standards.}
The procedure described in this work provides an ongoing method for adding other properties of water to a database by critical review and
follows standards established outside thermophysics. 
The International
Vocabulary of Metrology defines reference data as data ``obtained from an identified source, critically evaluated,
and verified for accuracy'' (VIM~5.16)\cite{JCGM200}. The locator of every value, the two independent readings
compared against the page images and the comparison with the compilers' copies identify the source and verify the
transcription; the assessment of Table~\ref{tab:categories} is the critical evaluation. The Guide to the Expression of
Uncertainty in Measurement asks that all the information needed to re-evaluate a measurement be available to others,
and that a report ``give all corrections and constants used in the analysis and their sources'' (GUM~7.1.1,
7.1.4)\cite{JCGM100}. The current database follows this prescription with a method record of each data set, the auxiliary water properties named in each reduction, and the separation of the printed values, the corrections with their evidence, and the nuisances with
their priors.

\paragraph{Use of AI assistance.}
A generative-AI assistant (Claude, Anthropic; used as a research and coding agent) was used under the author's direction to make both readings of each
table from the page images; translate and gloss the Russian text; compare the
transcriptions with the compilers' copies; write the scripts that recompute 
comparisons with IAPWS-95; search the literature; and help draft and edit the
text. Every assessment, correction and recommendation is the author's. The safeguards
are those of the method itself: the two readings of each table are compared cell by
cell and every difference is resolved against the page image; each transcribed series
is checked against its own run, the paper's converted columns, the compilers' copies
and IAPWS-95, which exposes transcription and unit errors as outliers; and the locators,
method records, corrections and scripts are released with the database, so that every
value and comparison can be checked by others. Bibliographic entries drafted with AI
assistance were verified against the original publications. 

% ===========================================================================
\section{The setting}
\label{sec:setting}

The Soviet work on water between 1953 and 1984 was mainly a power-engineering
program aimed at supercritical steam plant. Its target was the international
skeleton tables. Almost every paper compares itself with the 1934 International
Skeleton Table, then with the Soviet draft of 1962, then with the 1963 tables of
the 6th International Conference on the Properties of Steam (ICPS). As Sirota and
Mal'tsev record,\cite{SirotaMaltsev1962b} the International
Coordinating Committee added to the new skeleton tables a reference point at 225\,\kgf\
(22.06\,MPa) and 375\degC, the one nearest the critical point, because interpolation there is
hardest. Since this point lies almost on the critical isobar, about 1\,K above $T_c$, the VTI
heat capacities on their 224.95\,\kgf\ isobar became especially important. From 1970 the yardsticks were the IFC-67/68 formulations and
Kell and Whalley's equation for the liquid\cite{KellWhalley1975}.

The main outlet was \emph{Teploenergetika}, founded in 1954 and Sheindlin's first MEI
heat-capacity paper is in its first issue\cite{Sheindlin1954}. Near-critical and
metastable work went to \emph{Teplofizika Vysokikh Temperatur} (from 1963), and
shorter notes to \emph{Doklady Akademii Nauk SSSR}, \emph{Inzhenerno-Fizicheskii
Zhurnal} and \emph{Zhurnal Fizicheskoi Khimii}. Results were also presented as USSR
papers at the 5th (1956), 7th (1968), 9th (1979) and 10th (1984) ICPS. Two monographs
were translated for the U.S. National Bureau of Standards and the National Science
Foundation: the Amirkhanov book\cite{Amirkhanov1969} and the volume containing
Borzunov \emph{et al.}\cite{Borzunov1974}.

Calibration was centralized in the state metrology institutes. VNIIM is the
D.~I.~Mendeleev All-Union Research Institute of Metrology, Leningrad. VNIIKSMIP,
later VNIIK, is the All-Union Research Institute of the Committee of Standards,
Measures and Measuring Instruments, Moscow. VNIIFTRI is the All-Union Research
Institute for Physical-Technical and Radio-Technical Measurements, near Moscow.

The laboratories both fed and used a chain of national tables. These were the VTI
handbook (1956); Vukalovich's tables (1958; MEI edition 1965); and Vukalovich, Rivkin
and Aleksandrov, \emph{Tables of Thermophysical Properties of Water and Water Vapor}
(1969). These tables are not data, but they enter the record because later
measurements were reduced with them. Vukalovich's 1958 derivatives were used to move
the MEI enthalpy runs to round states (Sec.~\ref{sec:mei-h}) and the Ural densities are
referred to the 1969 saturation densities (Sec.~\ref{sec:ural}).

% ===========================================================================
\section{VTI: the All-Union Thermal Engineering Institute, 1956--1970}
\label{sec:vti}

The All-Union Thermal Engineering Institute (VTI), Moscow, ran two measurement lines: Sirota's flow-calorimeter heat
capacities (1956--1970, Sec.~\ref{sec:vti-cp}) and Rivkin's constant-volume piezometer densities (1962--1966,
Sec.~\ref{sec:vti-pvt}).

\paragraph{People and supporting institutes.}
Sirota and Timrot\cite{SirotaTimrot1956} credit Timrot, Vargaftik and Rivkin's 1948 study of the
\cp\ of steam\cite{TimrotVargaftikRivkin1948} for the experimental design. A.~M.~Sirota led
every paper from 1956 to 1970, with B.~K.~Mal'tsev (1959--1963), A.~Ya.~Grishkov
(1963--1970) and A.~G.~Tomishko (1970). P.~E.~Belyakova and Z.~Kh.~Shrago did the
reduction and table work. VTI's Water Department prepared high-purity water for the
near-critical runs. Thermometers were calibrated at VNIIM (0\degC, 100\degC\ and the
zinc point; 1961 and 1964), at VNIIKSMIP (1965), and at VNIIK (1970).

On the piezometer line, S.~L.~Rivkin devised the method and led every paper. His co-authors were
T.~S.~Akhundov (1962--1966), G.~V.~Troyanovskaya (1964), and E.~A.~Kremenevskaya and
N.~N.~Asadullaeva (1966). By 1966 a second rig of the same design was in use in the
laboratory of the Azerbaijan Institute of Oil and Chemistry in Baku. It differed only
in its plexiglass inspection port\cite{Rivkin1966}.

\subsection{Isobaric heat capacity by flow calorimetry, 1956--1970}
\label{sec:vti-cp}

VTI's \cp\ program is the most valuable Soviet heat-capacity record.
Nine papers provide 813 measured points from $-1.6$ to 694\degC\ and up to
1{,}000\ \kgf (98.1\,MPa) \cite{SirotaTimrot1956,Sirota1958,SirotaMaltsev1959,SirotaMaltsev1960,SirotaMaltsev1962a,SirotaMaltsev1962b,Sirota1963,SirotaGrishkov1966,Sirota1970}.
The stated systematic errors are 0.2--0.5\,\% for the liquid and supercritical measurements
of 1959--1970 and larger for the low-pressure steam of 1956 and 1958: 0.7--1.5\,\% in 1956, and
in 1958, with the rebuilt calorimeter, 1--1.5\,\% near saturation and up to 0.75\,\% above
400\degC. With those allowances, 809 of the points are suitable for reference-level evaluation.

\paragraph{Method.}
Water circulated in a closed loop driven by a gear pump. In 1956--1958 the pump motor ran in compressed nitrogen held near the measurement pressure, so the pump shaft gland between the water and motor carried only the few atmospheres the pump developed\cite{SirotaTimrot1956}.
Beginning in 1959 the pump was glandless, driven by a squirrel-cage motor with water-resistant stator
insulation that ran in the pressurized water itself\cite{SirotaMaltsev1959}. The water passed a boiler and
a main calorimeter held in a nitrate-salt bath, then a flowmeter calorimeter near
30\degC. The main calorimeter had an electric heater, a multi-junction heat-flux
meter for the losses, and a differential thermocouple for $\Delta t$. The mass flow
$G$ was measured calorimetrically in the flowmeter, so every printed \cp\ scales with
the water \cp\ assumed there. The reduction is
\begin{equation}
c_p = \frac{Q - q}{G\,(\Delta t + \Delta t_{\mathrm{thr}})},
\end{equation}
with $Q$ the heater power, $q$ the measured loss and $\Delta t_{\mathrm{thr}}$ the
throttling correction\cite{SirotaTimrot1956}. The printed value is a mean over
$\Delta t \approx 1$--11\,K, assigned to the mean water temperature. For the
1{,}000\,\kgf\ work the thermometer wells were made of Kh18N10T, a titanium-stabilized
austenitic stainless steel equivalent to AISI~321, and the calorimeters were
argon-arc welded\cite{SirotaGrishkov1966}. Table~\ref{tab:vti-cp} gives the
apparatus line and the papers.

\begin{table}[!htbp]
\centering
\caption{VTI flow-calorimeter \cp\ papers. ``Pts'' counts the printed measured points;
the last column gives the assessment (Table~\ref{tab:categories}). Recommended
corrections, nuisances and priors are in Table~\ref{tab:nuisances}.}
\label{tab:vti-cp}
\small
\begin{tabular}{p{0.15\linewidth}p{0.16\linewidth}p{0.05\linewidth}p{0.24\linewidth}p{0.15\linewidth}p{0.13\linewidth}}
\toprule
Paper & Range & Pts & Apparatus; flowmeter water \cp & Stated uncertainty & Assessment \\
\midrule
Sirota \& Timrot 1956\cite{SirotaTimrot1956} & steam, 1.96--11.8\,MPa, to 380\degC & 62 & steam calorimeter, three parallel coils, silver leads; measured \cp\ (Osborne \emph{et al.}\cite{Osborne1939a}) with Koch's pressure term\cite{Koch1934} & scatter 0.2--0.3\,\%; systematic 0.7--1.5\,\% & A$^\dagger$ (61), W (1) \\
Sirota 1958\cite{Sirota1958} & steam, 1.96--14.7\,MPa, to 554\degC & 29 & same loop, calorimeter rebuilt (gold leads, guard heater) & 1--1.5\,\% near saturation; $\le 0.75$\,\% above 400\degC & A$^\dagger$ \\
Sirota \& Mal'tsev 1959\cite{SirotaMaltsev1959} & liquid, 10--500\degC, to 49.0\,MPa & 230 & new water apparatus, coaxial coils, Pt resistance thermometer; \cp\ computed from p-v-T & systematic 0.2--0.4\,\% & A$^\ddagger$ \\
Sirota \& Mal'tsev 1960\cite{SirotaMaltsev1960} & 29.4--49.0\,MPa, 463--599\degC & 26 & 1959 apparatus & scatter 0.2--0.3\,\%; systematic $\le 0.6$\,\% & A$^\ddagger$ \\
Sirota \& Mal'tsev 1962a\cite{SirotaMaltsev1962a} & critical region, 12.3--27.0\,MPa & 252 & 1961 rebuild: single-path calorimeter, new boiler & as 1959 & A$^\ddagger$ (249), S (3) \\
Sirota \& Mal'tsev 1962b\cite{SirotaMaltsev1962b} & steam near saturation, 5.88--22.1\,MPa & 44 & 1962a apparatus & $\pm0.5$\,\% scatter at 5.88\,MPa & A$^\ddagger$ \\
Sirota \emph{et al.} 1963\cite{Sirota1963} & 58.8--78.5\,MPa & 58 & same; flowmeter \cp\ from Kennedy--Holser--Knight, printed & random 0.2--0.3\,\%; systematic $\le 0.5$\,\% & A \\
Sirota \& Grishkov 1966\cite{SirotaGrishkov1966} & 39.2--98.1\,MPa, 180--694\degC & 60 & rebuilt for 98.1\,MPa; PtRh--Pt thermocouple & scatter 0.2--0.3\,\%; systematic $\le 0.5$\,\% & A \\
Sirota \emph{et al.} 1970\cite{Sirota1970} & $-1.6$ to 32.5\degC, 19.6--98.1\,MPa & 52 & new low-temperature apparatus; flowmeter \cp\ from Kell and Whalley & scatter 0.05--0.1\,\%; limiting systematic 0.3\,\% & A \\
\bottomrule
\multicolumn{6}{p{0.95\linewidth}}{\footnotesize $^\dagger$ The authors' re-reduction ($-0.1$ to $-0.3$\,\%) applies; see text.
$^\ddagger$ The flowmeter re-reduction to IAPWS-95 water ($+0.004$ to $+0.145$\,\%) applies; see text.}
\end{tabular}
\end{table}

\paragraph{Measured and reduced values.}
Every measurement paper gives three tables: the measured points, graphically
smoothed \cp\ at round $t$ and $p$, and an enthalpy table from integrating the
smoothed values. Only the measured points are observations. Four further VTI papers
contain no new measurements:
\begin{itemize}
\item Sirota and Belyakova\cite{SirotaBelyakova1959} computed the high pressure  \cp\ of the
flowmeter water at 20--40\degC\ and up to 500\,\kgf. They integrated
$(\partial c_p/\partial p)_T = -T(\partial^2 v/\partial T^2)_p$ from the 1-atm values
using the p-v-T data of Kennedy, Knight and Holser\cite{KennedyKnightHolser1958}, Smith and
Keyes\cite{SmithKeyes1934} and Amagat (as tabulated by Dorsey\cite{Dorsey1940}), none of them VTI work.
This allowed them to re-reduce the earlier high-pressure measurements on the basis of an improved flow determination.
The paper also provides smoothed values based on the 1959 measurements and integrated
enthalpies. Neither compilation lists it, but its calculated saturated-liquid \cp\ below
300\degC\ is part of Sirota's 1963 saturation table (discussed below), which both compilations carry.
\item Sirota, Belyakova and Shrago\cite{Sirota1966} give tables from an implicit
equation computed on VTI's Ural-2, a first-generation Soviet digital computer. Their
Table~2 reprints 138 earlier VTI points; six of the 1956 points appear there, re-reduced based on the new flowmeter  \cp\ (see Corrections, below). 
Both compilations carry the reprinted numbers as a separate data set; Wagner
and Pru{\ss} selected all 138 values, so most of the reprinted points enter the fit of
IAPWS-95 twice.
\item Sirota\cite{Sirota1963b} gives a saturation-curve table of $c_p'$ and $c_p''$
compiled from calculated values, VTI isobars extrapolated to saturation, and smoothed
literature values. Wagner and Pru{\ss} selected 36 values of each as data and included
them in the fit of IAPWS-95.
\item Sirota and Shrago\cite{SirotaShrago1968} give \cp\ computed from Kell and
Whalley's equation, including the 30\degC\ values used as the 1970 flowmeter \cp.
\end{itemize}

Both 1962 papers also print a ``true'' \cp, which converts the step mean to a point value
using the curvature of the authors' smoothed isobar, found by graphical construction. Where
\cp\ varies linearly across the step the two are the same, but as the curvature grows (near
saturation and at the maxima) the true value deviates from the step value with corrections 
from $-14$ to $+4.4$\,\%. The step mean with its $\Delta t$ is the measurement while the true value is derived and is not recommended for reference evaluations. Of the 144 true values
(127 in 1962a, 17 in 1962b), 31 reached both compilations as if measured: 23 of 1962a copied in
place of the step mean, and 8 of 1962b that Sirota \emph{et al.}\cite{Sirota1966} reprinted
among their experimental values.

As to the pressure basis, only the 1960 and 1962a papers state ``ata'' (absolute). For 1956 the data settle the question,
because with gauge pressure the lowest steps would cross saturation and \cp\ would fall
2--4\,\% low. Thus, the pressures are read as absolute throughout.

\paragraph{Corrections.}
Sirota\cite{Sirota1958} declares one 1956
point (20\,\kgf, 351.45\degC) erroneous. Sirota \emph{et al.}\cite{Sirota1966} re-reduced all
the 1956 and 1958 data with their newly estimated high pressure flowmeter \cp, which lowers them by  a stated 0.1--0.3\,\%, and used
the corrected values in construction of  their interpolation equation.  However, the corrected
values are given only for  six points of the 1956 120\,\kgf\ isobar ($-0.21$ to
$-0.35$\,\%), shown in their Table~2 to illustrate that correction. 
Sirota and
Mal'tsev\cite{SirotaMaltsev1962b} publish an erratum to 1962a, without stating a reason: the isobars
printed 230.1 and 225.1\,\kgf\ are restated as 229.95 and 224.95\,\kgf, and the temperatures of the 229.95,
240 and 275\,\kgf\ isobars, all 1961 runs, are 0.05\degC\ lower. This is the only temperature
correction the authors published.  An error of this
kind is what the group expected near the critical point, where \cp\ is so steep that a few
hundredths of a kelvin in the assigned temperature exceed the stated error in \cp. 

In several papers the authors noted differences with earlier work without making corrections.
In 1962a they attributed the large
departures of Timrot, Vargaftik and Rivkin's 1948 \cp\cite{TimrotVargaftikRivkin1948}, a data set
not reviewed here, on the 225 and 230\,\kgf\ isobars to temperature errors of 0.3--0.6\degC; and in 1966, they suggested that 32 of 57 VTI points would agree better with their interpolation
equation if temperatures in the critical regime were offset within 0.03\degC.
Misprints are corrected as follows:
\begin{itemize}
\item 1959: \cp\ 3.890 $\to$ 2.890 and $t$ 293.78 $\to$ 298.78;
\item 1962a: \cp\ 3.372 $\to$ 2.372, and two transposed temperatures at 240\,\kgf;
\item 1962b: true \cp\ 4.293 $\to$ 6.293;
\item 1963: \cp\ 1.683 $\to$ 1.688 and 1.203 $\to$ 1.208, the latter confirmed by the authors' 1966 reprint;
\item 1970: two pressure labels interchanged.
\end{itemize}

\paragraph{Evaluation: the near-critical isobars.}
On the 1962a isobars farther from the critical point at 240, 250 and 275\,\kgf\ the heat-capacity maxima lie within
0.04--0.06\,K of IAPWS-95, inside the authors' state errors (piston gauge 0.05\,\%, about
0.04\,K at the critical pressure; inlet temperature $\pm0.01$\degC).  
The two isobars closer to the critical point, when
compared with IAPWS-95 as
enthalpy differences,  fits best within 0.03\,\kgf\ of the printed pressure (230.1 and
225.1\,\kgf), whereas at the 
erratum's pressure the heat-capacity maximum of the 230.1\,\kgf\ isobar would lie 0.11\,K too
warm.  The comparison is not fully independent, since
IAPWS-95 was fitted to these points with their printed pressures, but the position of the
maximum is also fixed by Rivkin's near-critical p-v-T data. The erratum pressures coincides with
the convention of the 1962b isobars which are reported at the same non-round values (199.95 and 224.95\,\kgf).  
However, these newer runs were taken with a different pressure regulation and they match near critical point behavior at their printed pressures.
The pressure part of the erratum is therefore not accepted.
The temperature part of the  erratum, on the other hand, and the shift of Levelt Sengers
\emph{et al.}\cite{LeveltSengers1983} are the same successful correction to the measurement. Near the critical point the
error lies in the assigned temperature rather than in the measured heat; where \cp\
changes by several percent per 0.1\,K, these points are usable only with an uncertainty that
includes the error of the assigned state.

Levelt Sengers \emph{et al.}, and Wagner and Pru{\ss} after them, applied the $-0.05$\,K shift to four
isobars, adding 250\,\kgf\ (24.52\,MPa), which the authors' erratum does not mention. With IAPWS-95 held
fixed, the three isobars of the erratum fit best 0.03--0.04\,K below their printed temperatures, as the
erratum says, but the 250\,\kgf\ isobar fits best about 0.04\,K above its printed temperatures, although
IAPWS-95 was itself fitted to the shifted values. The shift is therefore justified on the three isobars
the authors named and not on the fourth.

\paragraph{Evaluation: the 1970 low-temperature data.}
IAPWS-95 is not a firm reference at these states. Its isobaric heat capacities rest largely on
the VTI measurements, and its behaviour at low temperatures, especially at high pressures, does
not match the best modern data\cite{HarveyHrubyMeier2023}. The 1970 values are therefore
also compared with the heat capacities of Troncoso\cite{Troncoso2017}, the only modern
calorimetry at these states. Between about 10 and 30\degC\ the 1970 values agree with both:
with IAPWS-95 within 0.05\,\% on average, and on the 1{,}000\,\kgf\ isobar (98.1\,MPa) with
Troncoso's 100\,MPa scan at a constant ratio to within 0.1\,\% at 15 and 32\degC\ (the 2\,MPa
difference bridged with IAPWS-95). Below about 10\degC\ the difference grows: against IAPWS-95
the deviations average $+0.22$\,\% at 2--6\degC\ and $+0.41$\,\% below 2\degC, and against
Troncoso the 1970 values rise by 0.5--0.8\,\% at 0--6\degC. The earlier VTI
apparatus\cite{SirotaMaltsev1959} agrees with the 1970 data within 0.1\,\% at 12--13\degC,
where both have points. The difference is therefore an error of the 1970 apparatus that sets in
below about 10\degC. 

The source of this error is not established. A sensitivity error of the thermocouples would cancel at the flowmeter temperature and grow away from it, but the calibration (28 points at 0--80\degC, cubic fit with standard deviation 0.23\,\textmu V) fixes the sensitivity near 0\degC\ to better than 0.05\,\%,
an order of magnitude too small. More likely the error lies in the runs below about 10\degC, which were cooled by tap water and, below 4\degC, by refrigeration.
The authors attribute the larger scatter below 4\degC\ to fluctuations of the inlet temperature, and those runs depend most on the
corrections for heat exchange and for the calorimeters' own heat capacity under drifting temperature, neither of which can be checked from the paper.
Six 4\degC\ points were also revised
between the 1968 report (next paragraph) and the 1970 paper, and five of them
were raised, which adds to the excess. The values above about 10\degC\ are suitable for reference-level
evaluation; below it they carry an error that grows to about 0.5\,\% near 0\degC, which an
evaluation should represent by a temperature-dependent level referenced to 30\degC\ rather
than by a constant level.

\paragraph{Evaluation: the 1968 conference report.}
Eighteen of the 1970 points were first given in a preliminary report by Sirota and Grishkov to
the 7th ICPS (Tokyo, 1968)\cite{SirotaGrishkov1968}. The full report is not available, but the values are
listed in both compilations. Twelve agree with the 1970 print within the 0.03\,\%
of the compilers' conversion (rounding to fewer digits and temperature-scale conversion), while six near 4\degC\ differ: in 1970 five are higher by
0.05--0.12\,\% and one is lower by 0.10\,\%. Although the 1970 paper is the record of these measurements, both compilations file the report beside it as a separate data set, and Wagner and Pru{\ss} selected all 18 of its points as well
as 51 of the 52 of 1970, so these 18 measurements enter the IAPWS-95 data set twice.

\paragraph{Recommended treatment.}
The VTI heat capacities should be used with the following corrections (summarized with the other laboratories in Table~\ref{tab:nuisances}):
\begin{itemize}
\item \emph{Flowmeter.} The 1959--1962b values, and the 1956 and 1958 values once re-reduced by
the authors in 1966 (next item), depend on the flowmeter water \cp\ of Sirota and
Belyakova's Table~1\cite{SirotaBelyakova1959}. Replacing it with IAPWS-95 water raises the
1959--1962b values by $+0.004$\,\% at 26\,\kgf\ to $+0.145$\,\% at 500\,\kgf\ (flowmeter at
30\degC), and the 1956 and 1958 values by $+0.018$\,\% at 20\,\kgf\ to $+0.045$\,\% at 150\,\kgf\
(flowmeter at 20\degC). The 1963 flowmeter values are printed in
the paper, and the Kell--Whalley values used in 1970 agree with IAPWS-95 to $\pm0.03$\,\%.
\item \emph{The 1966 re-reduction of 1956 and 1958.} The six printed values are used. For the
other 84 points (55 of 1956, all 29 of 1958) the correction is computed per isobar. Because the
steam \cp\ scales with the water \cp\ of the flowmeter, the correction is the ratio of the water
\cp\ of Sirota and Belyakova's Table~1\cite{SirotaBelyakova1959} to that of the original
reduction (the atmospheric-pressure \cp\ of Osborne \emph{et al.}\cite{Osborne1939a} with Koch's pressure term\cite{Koch1934}). It
depends on the pressure and on the temperature of the flowmeter water, which neither paper
states. At 120\,\kgf\ it is $-0.31$\,\% at 20\degC\ and $-0.15$\,\% at 30\degC, the temperature
given for the 1959 flowmeter\cite{SirotaMaltsev1959}. The six printed corrections average
$-0.30$\,\%. Had the flowmeter been at 30\degC, as in 1959, the change of water \cp\ alone would
lower them by only 0.15\,\%, half the printed amount, and the footnote identifies no other change.
The printed values therefore place the flowmeter near 20\degC.\ with the corrections being
$-0.06$, $-0.12$, $-0.17$, $-0.22$, $-0.27$ and $-0.37$\,\% at 20, 40, 60, 80, 100 and
150\,\kgf. This is consistent with the authors stated  0.1--0.3\,\%.
A flowmeter near room temperature in 1956 and one held at 30\degC\ from 1959 suggest that the earlier
flowmeter followed the laboratory temperature, which may have varied with the season between runs on
different isobars; the per-isobar levels absorb any such effect.
\item \emph{Calorimeter systematic errors.} Every printed \cp\ is $(Q-q)/[G(\Delta t+\Delta t_{\mathrm{thr}})]$, so the calibrations of the heater power, the heat-loss meter, the differential thermocouple and the flowmeter enter all the runs of one apparatus alike. The authors state the resulting systematic error for each apparatus, and it is allowed as a level within that bound, one for the runs of an apparatus that share these calibrations. The 1959 apparatus (1959 and 1960 papers) carries one level within 0.4\,\%, the stated 0.2--0.4\,\% (the 1960 paper bounds it at 0.6\,\%). The 1961 rebuild (1962a and 1962b) carries one level within 0.4\,\%, stated as for 1959 and confirmed by the 1961 control runs, and the 1963 data carry one level within the stated 0.5\,\%. The 1966 data carry a level on each of the five isobars, within the stated 0.5\,\%: the heat-loss and throttling corrections change with pressure, so their errors differ from one isobar to the next. Beyond the re-reduction, the 1956 and 1958 papers
carry the systematic errors their authors state: for 1956, for the same reason, a level on each of the six isobars,
within the stated 0.7--1.5\,\%; for 1958, measured with the rebuilt calorimeter, one level
within the 0.75\,\% stated above 400\degC, where most of its points lie.
\item \emph{Near-critical isobars.} The pressures are used as printed. The temperatures are lowered by 0.05\,K on the
230.1, 240 and 275\,\kgf\ isobars, as the authors' erratum\cite{SirotaMaltsev1962b} states, whereas the
250\,\kgf\ isobar, to which Levelt Sengers \emph{et al.}\cite{LeveltSengers1983} extended the shift, is kept at its
printed temperatures. One temperature offset is shared by the four isobars, with prior $0\pm0.05$\,K about
these values.

\item \emph{1970.} A level that depends on temperature below about 10\degC.
\item \emph{Misprints}, as listed under Corrections.
\end{itemize}

\paragraph{Compilations and comparisons.}
In determining a scaled critical point equation (based mainly on Rivkin's p-v-T data, Sec.~\ref{sec:vti-pvt}), Levelt Sengers \emph{et al.}\cite{LeveltSengers1983} independently found a temperature offset of the same
size as the Sirota and Mal'tsev 1962a\cite{SirotaMaltsev1962a} erratum. The \cp\ maxima on those isobars were displaced slightly in density, and lowering the temperatures by 0.05\,K removed the displacement. They applied the shift to all four near-critical isobars of 1962a, including
250\,\kgf, with the printed pressures, and Wagner and Pru{\ss} adopted it. 
Note that Wagner and Pru{\ss}'s
file ``Sirota \emph{et al.} 1966'' also treats reprinted points as new data (54 points of
1959, 21 of 1962a, 12 of 1963 and 14 of 1962b), and their compilation files the ten
1{,}000\,\kgf\ points of Sirota and Grishkov, which continue the 900\,\kgf\ column
without a new heading, at 900\,\kgf\ (the abstract, the smoothed table and the \cp\
values place them at 1{,}000\,\kgf). Sato
\emph{et al.} misread two 1963 temperatures. Both compilations also carry Sirota and Grishkov's 1968 conference report, an earlier release
of 18 of the 1970 points, as a separate data set.

VTI disputed the MEI heat capacities from the start. Sirota and
Mal'tsev\cite{SirotaMaltsev1959} show the MEI data 3--7\,\% off at 300--500\,\kgf.
Sirota \emph{et al.}\cite{Sirota1963} place the MEI maxima about 20\degC\ higher,
with differences up to 6\,\%, although the MEI tables agree with VTI to 2\,\%. The
comparison with IAPWS-95 in Sec.~\ref{sec:mei-cp} supports VTI.

% ===========================================================================
\subsection{p-v-T by constant-volume piezometer, 1962--1966}
\label{sec:vti-pvt}

Rivkin's group produced the most precise Soviet densities, mapping the critical
region at 0.04--0.05\,\%. Five papers\cite{RivkinAkhundov1962,RivkinAkhundov1963,Rivkin1964,RivkinTroyanovskaya1964,Rivkin1966}
give 1{,}030 $(p,v,T)$ points between 360 and 500\degC\ up to 600\,\kgf, together with
35 saturation pressures. Of these, 957 points and 27 saturation pressures are suitable
for reference-level evaluation; 60 of the remaining 73 density points are two-phase
states.

\paragraph{Method.}
The piezometer was a thick-walled sphere of fixed volume. It was not pressure-balanced (in
Russian usage, not ``unloaded''): the sample pressure acted across the wall against atmospheric
pressure outside, and the elastic dilation of the sphere is corrected with Love's formula
(less than 0.002\,\% in volume). The first was made of 1Kh18N9T, a titanium-stabilized austenitic stainless
steel (18\,\% Cr, 9\,\% Ni) equivalent to AISI~321 (outer diameter 140\,mm, inner
72\,mm, 184.740\,cm$^3$ at 20\degC). A second, built in 1962 for 600\,\kgf, was made of
EI-617 (KhN70VMTYu), a precipitation-hardened nickel-base superalloy of the Inconel
type (134/60\,mm, 121.149\,cm$^3\pm0.02$\,\%).

The piezometer sat in a molten-salt thermostat and was connected to room temperature by
capillaries (0.3\,mm bore). Mercury in a separate autoclave, driven by compressed nitrogen and
held at an electric contact in a 1\,mm capillary, transmitted the pressure and closed off the water;
the contact fixed the boundary to about $10^{-4}$\,cm$^3$. The volume at $p$ and $T$ is the
piezometer volume, calibrated with water at room temperature and 10--15\,ata and checked at 150
and 200\degC, corrected for thermal expansion (1.3\,\% at 425\degC, known to about 0.013\,\% of the
volume) and elastic strain. The mass at a state is the sum of the water released after it, down to
about 1\,ata, plus the vapour left in the piezometer, computed from its measured pressure and
temperature. Each release was collected under oil and weighed on a first-class analytical balance,
with corrections for the true mass of the weights and for air buoyancy from the room temperature
and barometric pressure (weighing error $<0.01$\,\%). The water in the capillaries (0.18\,cm$^3$,
the ballast volume) passed through the temperature gradient and had no known density. Its amount
at each state was measured with a dummy: the same capillaries without the piezometer, in the same
temperature field and at the same pressure, whose released water was weighed (a technique first
used by Timrot). The correction is 0.3--0.6\,\% of the sample at the lowest densities, known to
about 0.03\,\%\cite{RivkinAkhundov1962}.
\begin{itemize}
\item \emph{Temperature.} A molten-salt bath (45\,\% KNO$_2$, 55\,\% NaNO$_3$) with an
axial pump, read by two standard Pt resistance thermometers.
\item \emph{Pressure.} An MP-2500 dead-weight piston manometer (range 2{,}500\,\kgf,
accuracy class 0.01\,\%), its piston area certified by VNIIM.
\item \emph{1966 additions.} A P-308 precision DC potentiometer (accuracy 0.002\,\%)
for the thermometers, and the pressure logged against time for 8--10\,h at each
two-phase density.
\end{itemize}

\begin{table}[!htbp]
\centering
\caption{VTI piezometer papers. Assessment as in Table~\ref{tab:categories}.}
\label{tab:vti-pvt}
\small
\begin{tabular}{p{0.21\linewidth}p{0.25\linewidth}p{0.11\linewidth}p{0.17\linewidth}p{0.16\linewidth}}
\toprule
Paper & Range & Points & Stated uncertainty & Assessment \\
\midrule
Rivkin \& Akhundov 1962\cite{RivkinAkhundov1962} & 360--420\degC\ isotherms; isobars 24.5, 27.0, 29.4\,MPa & 297; 7 $p_s$ & $v \approx 0.05$\,\% & A 293, S 3, C 1; $p_s$: A 6, S 1 \\
Rivkin \& Akhundov 1963\cite{RivkinAkhundov1963} & 374.15--500\degC, 4.67--58.9\,MPa & 190 & $\le 0.05$\,\% (0.10\,\% at lowest $p$) & A 190 \\
Rivkin \emph{et al.} 1964\cite{Rivkin1964} & 13 isochores, $v = 2.506$--3.862\,cm$^3$\,g$^{-1}$, 372.8--389.1\degC & 121; 18 $p_s$ & $v \le 0.04$\,\% & A 108, S 13; $p_s$: A 13, D 5 \\
Rivkin \& Troyanovskaya 1964\cite{RivkinTroyanovskaya1964} & 16 isotherms 360--387\degC & 316; 10 $p_s$ & $T$ 0.01--0.02\degC; $p$ 0.01\,\%; $v \le 0.05$\,\% & A 261, S 44, C 10, W 1; $p_s$: A 8, S 2 \\
Rivkin \emph{et al.} 1966\cite{Rivkin1966} & 9 isotherms 371.99--374.95\degC, two rigs & 106 & $p$ 0.01\,\% & A 105, C 1 \\
\bottomrule
\end{tabular}
\end{table}

\paragraph{Measured and reduced values.}
The density tables of all five papers (Table~\ref{tab:vti-pvt}) print measured points.
Rivkin and Troyanovskaya\cite{RivkinTroyanovskaya1964} print round temperatures with the
pressure reduced to them; the runs lie within 0.04\degC. Rivkin
\emph{et al.}\cite{Rivkin1964} refer every point to the piezometer volume at
380\degC\ and reduce the points to exact isochores. Both reductions are small. Rivkin and Troyanovskaya print only the reduced values and not the run temperatures, but over at most 0.04\,K, at the
isochore slopes near $T_c$ (2.3--3.7\,\kgf\,K$^{-1}$), the pressure moves by at most 0.15\,\kgf, and an
error of 10\,\% in the slope they used would leave about 0.015\,\kgf. In Rivkin \emph{et al.} the true volume of each point differed from its isochore label by $-0.04$ to $+0.05$\,\%, which the authors remove with a pressure correction from the p-v slopes of the earlier VTI isotherms, at most 0.04\,\kgf\ at
389\degC\ and 0.01\,\kgf\ or less below 385\degC. The printed, reduced values are therefore the
observations: they are stored as printed, assessed as measured points, and carry no separate term for
the reduction. 

The tables of Rivkin \emph{et al.} 1964,
Rivkin and Troyanovskaya 1964 and Rivkin \emph{et al.} 1966\cite{Rivkin1966} print pressure in
both kgf\,cm$^{-2}$ and bar. The compilers used the bar column, although the
kgf\,cm$^{-2}$ column, the unit of the gauge, is the primary one. Comparing the two
columns exposed 14 inconsistencies in Rivkin and Troyanovskaya and 10 in the two papers of
Rivkin \emph{et al.} Most are misprints in the bar column, shown by the neighbouring points;
in six the bar value is a faulty conversion, by 0.02--0.10\,bar. In every case the
kgf\,cm$^{-2}$ column, the measurement, is used. Sato \emph{et al.} copied the bar column even where it is misprinted, as in
three entries of Rivkin and Troyanovskaya (230.36 for 220.36, 197.72 for 199.72 and
215.75 for 217.80\,bar). There the kgf\,cm$^{-2}$ value agrees with IAPWS-95 at the
printed temperature and density to 0.03\,MPa, whereas the bar value differs by 0.2--1\,MPa.

\paragraph{Corrections.}
The authors published no errata, so the three misprints in 1962, the one in 1963 and several
pressures in 1964 and 1966 are corrected in the present work.

\paragraph{Evaluation: the critical point.}
The group took $t_c = 374.15$\degC, $p_c = 225.63$\,\kgf\ (22.127\,MPa) and
$(\mathrm{d}p_s/\mathrm{d}T)_c = 2.728$\,\kgf\,K$^{-1}$ from earlier VTI work, and its isochores
gave $v_c = 3.165$\,cm$^3$\,g$^{-1}$ (316\,kg\,m$^{-3}$)\cite{Rivkin1964}. These values were not
measured as a critical point; they are the reference against which the group plotted and
classified its data. On ITS-90, 374.15\degC\ (IPTS-48) is 647.333\,K, 0.237\,K above the
IAPWS-95 critical temperature of 647.096\,K. The measurements do not depend on these values: each
density is the piezometer volume divided by a weighed mass at the measured pressure and temperature.

The values do, however, affect three of the group's results: its critical pressure, its corrected critical isotherm,
and its phase classification of six near-critical readings. First, its critical pressure is the pressure on
the 374.15\degC\ isotherm at its $v_c$. IAPWS-95 gives the same pressure at that state (22.1269\,MPa
against 22.1267\,MPa), but as a critical pressure the value is 0.063\,MPa (0.29\,\%) above the
IAPWS-95 value of 22.064\,MPa, because the isotherm is 0.24\,K supercritical. Second, Rivkin and
Akhundov\cite{RivkinAkhundov1963} found that the measured 374.15\degC\ isotherm keeps a small slope at
its inflection and adopted a corrected isotherm with zero slope, shifting the pressure by
0.02--0.05\,\kgf. They could not explain the slope, which they had also seen in their two-phase
pressures of heavy water, and suggested isotopic composition, traces of impurities or gravity as
causes. The correction enters only their critical pressure, which the tabulated points give within
0.01\,\kgf\ at their $v_c$, whereas their Table~1 prints the measured isotherm, whose pressures still fall by
0.29\,\kgf\ between 2.80 and 3.50\,cm$^3$\,g$^{-1}$. On ITS-90 the isotherm is supercritical, where a
slope is expected, and the tabulated, measured points are the observations. Third, Rivkin
\emph{et al.}\cite{Rivkin1964} report six readings at 373.90--373.98\degC\ as two-phase states and give
their pressures as saturation pressures. Five of them lie 0.007--0.067\,K above $T_c$ on ITS-90 and are
single-phase states. This close to the critical point, the isotherms are nearly flat and a
single-phase reading cannot be distinguished from a plateau by its pressure. As single-phase states the five
agree with IAPWS-95 within 0.5--0.7\,kPa at 302--332\,kg\,m$^{-3}$ and 5\,kPa at 274\,kg\,m$^{-3}$. In the paper, each
appears twice, as a p-v-T point of the isochore table and as an entry of the saturation table. Here it is
used once, as the p-v-T point (A), and the saturation-table entry, which repeats its pressure and is
not a saturation pressure, is not used (D). The reading at 373.90\degC, 0.013\,K below $T_c$, remains a
two-phase state.

Near-critical isotherms also show a slope inside the two-phase region: $p_s$ falls by up to 0.03\,bar
between $\rho'$ and $\rho''$\cite{RivkinTroyanovskaya1964}. By 1966 the group concluded that $T_c$ lies
somewhat below 374.15\degC, citing Bridgman and Aldrich's 374.02\degC, which is still 0.11\,K above
the IAPWS-95 value on ITS-90. It also traced the density dependence of near-critical pressures, and
with it these slopes, to incomplete equilibration: the 1--2\,h it had allowed near the critical point
was too short\cite{Rivkin1966} (Sec.~\ref{sec:nearcrit}).

\paragraph{Compilations and comparisons.}
The compilers' main
losses are in coverage: Sato \emph{et al.} omit the two-phase plateau points, while Wagner and
Pru{\ss} select 161 of 297, 124 of 190, 82 of 316 and 73 of 106 points, and list one
1962 and one 1966 point twice. Three 1966 plateau points appear in neither compilation.

Rivkin and Akhundov\cite{RivkinAkhundov1962} agree with Keyes, Smith and Gerry to
0.1\,\% in $v$ and 0.05\,\% in $p$, and find Kirillin's MEI piezometer data
0.5--2.0\,\% high in $v$ at 225--380\,\kgf. Kirillin's papers (Sec.~\ref{sec:mei-kirillin})
confirm this: against IAPWS-95 their volumes on the 388\degC\ isotherm above 25\,MPa lie
0.8--2.7\,\% high.

% ===========================================================================
\section{MEI: the Vukalovich--Kirillin--Sheindlin school, 1953--1980}
\label{sec:mei}

The Moscow Power Engineering Institute (MEI) ran three experimental lines on water for isobaric heat capacity, steam enthalpy and p-v-T.
Its p-v-T data from 1959 on and its steam-enthalpy data are reliable; Kirillin's
piezometer volumes of 1953 and 1958, and those of 1955 below 420\degC, are not. Its flow-calorimeter heat capacities
deviate from IAPWS-95 by 1.6--1.9\,\% rms in the smooth region, comparable to their
stated maximum errors, and by up to 13\,\% at the maxima; they are suitable
for comparison only. In the 1970s Aleksandrov's group added high-quality densities and
sound speeds.

\paragraph{People.}
M.~P.~Vukalovich, editor of the national steam tables, heads most of the papers and
edited the Amirkhanov monograph. V.~A.~Kirillin's piezometer method underlies the
p-v-T work; he measured with L.~I.~Rumyantsev (1953), V.~N.~Zubarev (1955) and S.~A.~Ulybin (1958--1959). A.~E.~Sheindlin led the heat-capacity and later the enthalpy calorimetry;
by 1964 his group signed as the ``Scientific research institute for high temperatures
at MEI''. The other authors are D.~S.~Rasskazov (\cp); V.~N.~Zubarev and
P.~G.~Prusakov (enthalpy); Zubarev, A.~A.~Aleksandrov, later Prusakov and
V.~V.~Barkovskii (p-v-T), with Yu.~Ya.~Kalinin in 1959; V.~V.~Sychev, E.~E.~Shpil'rain and N.~I.~Gorbunova
(enthalpy calorimetry with Sheindlin); and T.~S.~Khasanshin, D.~K.~Larkin and
A.~I.~Kochetkov in the 1970s, with N.~V.~Tsederberg in 1972. Instruments were certified at VNIIKSMIP, where the
sulphur point was taken as 444.60\degC, and at VNIIM. Tables~\ref{tab:mei} and \ref{tab:mei2} list the
papers.

\begin{table}[!htbp]
\centering
\caption{MEI papers: heat capacity and enthalpy (density and speed of sound in Table~\ref{tab:mei2}). $h$, specific enthalpy; $\rho$, density; $w$, speed of sound. Assessment as
in Table~\ref{tab:categories}; corrections, nuisances and priors in Table~\ref{tab:nuisances}.}
\label{tab:mei}
\footnotesize\renewcommand{\arraystretch}{0.97}
\begin{tabular}{p{0.05\linewidth}p{0.25\linewidth}p{0.2\linewidth}p{0.12\linewidth}p{0.14\linewidth}p{0.13\linewidth}}
\toprule
 & Paper & Range & Points & Stated uncertainty & Assessment \\
\midrule
\cp & Sheindlin 1954\cite{Sheindlin1954} & 29.4--49.0\,MPa, 193--661\degC & 240 & 2\,\% max & C \\
\cp & Rasskazov \& Sheindlin 1957\cite{RasskazovSheindlin1957} & 29.4--49.0\,MPa, 283--686\degC & 317 & 1.5\,\% max & C 304, S 13 \\
\cp & Vukalovich \emph{et al.} 1958\cite{VukalovichSheindlinRasskazov1958} & 53.9--68.6\,MPa, 280--700\degC & 116 & 2\,\% max & C \\
$h$ & Vukalovich \emph{et al.} 1958\cite{Vukalovich1958} & 19.6--39.7\,MPa, 450--550\degC & 48 runs & 6.3\,kJ\,kg$^{-1}$ max & W \\
$h$ & Vukalovich \emph{et al.} 1962\cite{VukalovichZubarevPrusakov1962} & 400--610\degC & 460 runs; 55 means & 6.3\,kJ\,kg$^{-1}$ max & A$^\ast$ runs; D means \\
$h$ & Vukalovich \emph{et al.} 1963\cite{Vukalovich1963} & 2.43--51.6\,MPa, 400--714\degC & 399 runs; 48 means & 6.3\,kJ\,kg$^{-1}$ max & A$^\ast$ 398, C 1; D means \\
$h$ & Sheindlin \emph{et al.} 1963\cite{SheindlinSychev1963} & 19.6--49.0\,MPa, 189--398\degC & 20 runs & 9.2\,kJ\,kg$^{-1}$ max & A$^\S$ 19, W 1 \\
$h$ & Sheindlin \& Gorbunova 1964\cite{SheindlinGorbunova1964} & 19.6--49.0\,MPa, to 461\degC & 55 runs + 17 smoothed & not stated & A$^\S$ 55, D 17 \\
\bottomrule
\multicolumn{6}{p{0.95\linewidth}}{\footnotesize $^\ast$ With an enthalpy offset (loss elimination, condensate reference) and a level (cooling-water heat) allowed per paper (Table~\ref{tab:nuisances}; Sec.~\ref{sec:mei-h}). $^\S$ With an offset (inlet-water enthalpy) and a level (flowmeter and heater calibration) shared by both papers (Table~\ref{tab:nuisances}; Sec.~\ref{sec:mei-h2}).}
\end{tabular}
\end{table}

\begin{table}[!htbp]
\centering
\caption{MEI papers, continued: density and speed of sound.}
\label{tab:mei2}
\footnotesize\renewcommand{\arraystretch}{0.97}
\begin{tabular}{p{0.05\linewidth}p{0.25\linewidth}p{0.2\linewidth}p{0.12\linewidth}p{0.14\linewidth}p{0.13\linewidth}}
\toprule
 & Paper & Range & Points & Stated uncertainty & Assessment \\
\midrule
$\rho$ & Kirillin \& Rumyantsev 1953\cite{KirillinRumyantsev1953} & 298--650\degC, 5.69--51.4\,MPa & 269 & 0.2\,\% max & C 268, S 1 \\
$\rho$ & Kirillin \& Zubarev 1955\cite{KirillinZubarev1955} & 375--500\degC; 7.49--93.4\,MPa & 133 & 0.1--0.2\,\% max & A 62, C 68, W 3 \\
$\rho$ & Kirillin \& Ulybin 1958\cite{KirillinUlybin1958} & 368.82, 400, 410\degC; 10.1--48.4\,MPa & 29 & $p$, $t$ 0.05\,\% & C 27, S 2 \\
$\rho$ & Kirillin \& Ulybin 1959a\cite{KirillinUlybin1959a} & 600, 620, 650\degC; 6.95--49.6\,MPa & 27 & 0.25\,\% max & A \\
$\rho$ & Kirillin \& Ulybin 1959c\cite{KirillinUlybin1959c} & 388, 500--620\degC; 13.1--70.3\,MPa & 80 & 0.2\,\% max & A 78, C 2 \\
$\rho$ & Vukalovich \emph{et al.} 1959\cite{VukalovichZubarevAleksandrovKalinin1959} & 50--300\degC, to 120.7\,MPa & 77 & 0.06--0.08\,\% max & A 76, C 1 \\
$\rho$ & Vukalovich \emph{et al.} 1961\cite{Vukalovich1961} & 400--650\degC, to 118.3\,MPa & 175 & 0.2\,\% & A \\
$\rho$ & Vukalovich \emph{et al.} 1962\cite{Vukalovich1962} & 700--900\degC, to 118.4\,MPa & 147 & 0.2\,\% & A \\
$\rho$ & Zubarev \emph{et al.} 1977\cite{Zubarev1977a,Zubarev1977b} & 673--1{,}123\,K, 30--200\,MPa & 58 + 54 & 0.1--0.2\,\% & A \\
$\rho$ & Tsederberg \emph{et al.} 1972\cite{Tsederberg1972} & 120, 150\degC; 4.0--97.8\,MPa (H$_2$O controls) & 15 & 0.03\,\% max & A 15 \\
$\rho$ & Aleksandrov \emph{et al.} 1976a\cite{Alexandrov1976a} & $-9$ to 5\degC, 5--100\,MPa & 61 & not stated (Kell--Whalley within 0.005\,\%) & A \\
$\rho$ & Aleksandrov \& Larkin 1974\cite{AlexandrovLarkin1974} & 150--380\degC & 96 & not stated & W (superseded) \\
$\rho$ & Aleksandrov \emph{et al.} 1976b\cite{Alexandrov1976b} & 150--380\degC & 96 & not stated & A 6, C 90 \\
$w$ & Aleksandrov \& Larkin 1976\cite{AlexandrovLarkin1976} & $-3$ to 374\degC, to 70\,MPa & 195 & 0.008--0.02\,\% (without the state) & A 190, S 5 \\
$w$ & Aleksandrov \& Kochetkov 1979\cite{AlexandrovKochetov1979a} & 266--423\,K, to 100\,MPa & 60 & 0.02--0.03\,\% rms & A \\
$w$ & Aleksandrov \& Kochetkov 1980\cite{AlexandrovKochetov1980} & 473--673\,K, 40--99\,MPa & 37 & 0.02--0.03\,\% rms & A 30, C 7 \\
\bottomrule
\end{tabular}
\end{table}

\subsection{Isobaric heat capacity by flow calorimetry, 1954--1958}
\label{sec:mei-cp}

\paragraph{Method.}
The MEI calorimeter placed a cold calorimeter (the flowmeter) and a hot calorimeter in
autoclaves at full pressure, with a regenerative heat exchanger between
them\cite{Sheindlin1954}. Each run had three periods (heater off, on, off), and
$\Delta t$ was read from the interpolated cooling curve, so that only the extra loss caused by the heating enters.
Sheindlin estimated this loss at no more than 0.25--0.3\,\% of the heat input in each calorimeter and, because the
two are of the same order, left it out of the working equation, in which the hot-calorimeter heat capacity is the
ratio of the two calorimeters' readings; his error budget allowed 0.15\,\% for it. The equality of the losses was
assumed, and no test of the loss at different temperatures was reported, although the cold calorimeter worked near room
temperature and the hot one at up to 700\degC\ inside a separately heated autoclave. The cold-calorimeter water \cp\ is
Koch's atmospheric value\cite{Koch1934} with a computed pressure term.

\paragraph{Evaluation.}
Away from the \cp\ maxima ($c_p < 5.2$\,kJ\,kg$^{-1}$\,K$^{-1}$) the three papers deviate from
IAPWS-95 by 1.6, 1.9 and 1.8\,\% rms (1954, 1957, 1958); over all points by 2.9--3.5\,\%.
The deviations rise with temperature in all three papers, from $-1$ to $-2$\,\% at 200--350\degC\ to $+2.5$ to
$+4.4$\,\% at 650--700\degC. An unbalanced loss has this sign, since heat lost from the hot calorimeter lowers $\Delta t$
and raises \cp\ while heat lost from the cold one lowers it. However, a loss that grows with temperature would have to change
by 4--6\,\% of the heat input across the range, more than ten times Sheindlin's estimate.
At the maxima Sheindlin's 1954 data lie $+9$ to $+13$\,\% on the steep side at 300\,ata (29.4\,MPa)
and $-7$\,\% beyond the peak. Replacing the cold-calorimeter water \cp\ with IAPWS-95
values would change the results by between $-0.2$\,\% (at 30\degC) and $+0.5$\,\% (at
70\degC), but the cold-calorimeter temperature is not stated, so the correction cannot
be made; in any case it is far smaller than the deviations.

\paragraph{Compilations and comparisons.}
Neither compilation carries the measured points of the three papers, and Wagner and Pru{\ss} did not use
them. Duplicate publications and derived MEI tables are listed in Appendix~\ref{app:notused}.

\subsection{Steam enthalpy by throttling calorimetry, 1958--1963}
\label{sec:mei-h}

\paragraph{Method.}
The method of Vukalovich, Zubarev and Prusakov\cite{Vukalovich1958} utilized two
identical flow paths. Steam left the measuring chamber, where $p$ and $t$ were read,
through two tubes into a right and a left half of the apparatus, built alike. In each
half the steam was throttled to near-atmospheric pressure and then condensed and cooled
in a water-cooled coil calorimeter; the heat $Q$ taken up by the cooling water, the
condensate mass $G_k$ and the condensate temperature $t_k$ were measured. For each half
the heat balance is
\begin{equation}
G_k\,\bigl[i(p,t) - i_k(t_k)\bigr] = Q + q' + q'' ,
\end{equation}
where $i$ is the specific enthalpy (the authors' symbol; $h$ elsewhere in this review),
$i(p,t)$ that of the steam in the measuring chamber and $i_k(t_k)$ that of the condensate
leaving the calorimeter, $q'$ is the heat lost between the chamber and the calorimeter and
$q''$ the heat lost (or gained) by the calorimeter during the run. These losses were not measured. The
throttle valves were set so that one half carried twice the steam flow of the other.
Because the two halves are alike, the authors take $q'$ and $q''$ to be the same in both;
with unequal flows the two balances are then independent, and subtracting one from the
other eliminates the losses (the authors state this step but not its result, which in the notation used here is):
\begin{equation}
i(p,t) = \frac{Q_1 - Q_2 + G_{k1}\,i_k(t_{k1}) - G_{k2}\,i_k(t_{k2})}{G_{k1} - G_{k2}} .
\end{equation}
The losses are not small. Either half alone, without its loss term, gives $i_k + Q/G_k$, and this
falls short of $i$ by the loss per unit mass of condensate, $(q'+q'')/G_k$. The authors put that
shortfall at 17--25\,kJ\,kg$^{-1}$ for the high-flow half; the low-flow half,
with the same loss spread over half the condensate, falls short by twice as much. The assumption of equal losses was tested by swapping the larger flow between the two
halves. In the first runs (200\,\kgf, 470\degC) the two arrangements disagreed: six runs with
the larger flow through the left calorimeter average 10.5\,kJ\,kg$^{-1}$ more than three with it through
the right. After ``the calibration of all instruments was carried out more
carefully'' the difference disappeared; the authors do not say which instruments or what
changed. They kept swapping the flows in all later runs as a check. Pressure was read on piston gauges of M.~K.~Zhokhovsky's
design (25--1{,}000\,\kgf, 0.05\,\%).

The measured quantity is $i(p,t) - i_k$, the rise above a condensate near 1\,atm. Two auxiliary
quantities turn it into $i$, and neither is printed for the runs. The condensate enthalpy $i_k$ comes
from unnamed ``tables of thermodynamic properties of water and steam'', by date Vukalovich's own
(1955 or 1958 edition\cite{VukalovichTables1958}); their liquid enthalpy rests on the calorimetry of
Osborne \emph{et al.}\cite{Osborne1939a}, so the condensate reference adds an offset of 0.2\,kJ\,kg$^{-1}$
or less. The heat $Q$ comes from the weighed cooling water, its temperature rise of about 46\,K on
mercury thermometers, and its heat capacity as a function of temperature, taken from Kirillin and
Sheindlin's textbook\cite{KirillinSheindlin1950} in 1958 and from Stimson\cite{Stimson1955} in 1962, whose procedure the
1963 paper follows. Stimson's values are those of Osborne \emph{et al.}\cite{Osborne1939a}, which lie
0.01--0.06\,\% below IAPWS-95 at 0--100\degC; the textbook has not been seen. With the thermometry and the weighing, these sources bound a level on $i - i_k$ to
about 0.1\,\% (3\,kJ\,kg$^{-1}$). One step is not bounded by the papers: the elimination of the heat losses, which rests
on the assumption that the two halves lose the same heat. The loss correction is 0.6--2\,\% of the
enthalpy (1962, p.~58), or 20--60\,kJ\,kg$^{-1}$, so an error of a tenth in it would shift the enthalpies
by 2--6\,kJ\,kg$^{-1}$.

\paragraph{Measured and reduced values.}
The results are printed in one table per isobar (8 in 1962, 11 in 1963; in 1958 one per
state), and each row of a table is one run, with three enthalpies side by side: $i_{\mathrm{exp}}$
at the measured $p$ and $t$ of the run; $i$, the same run moved to the nearby round $p$ and $t$
with derivatives from Vukalovich's 1958 tables; and, once for each block of runs at the same
round state, their mean $i_{\mathrm{av}}$. Summary tables then collect the block means. Only $i_{\mathrm{exp}}$
is an observation; the other two columns are derived from it. Sato \emph{et al.}\ copied the runs for
1958 but the block means for 1962 and 1963.

\paragraph{Corrections.}
The 1962 paper reprocesses the losses with a flow-dependent heat-loss coefficient, which raises the
enthalpies by up to 10.5\,kJ\,kg$^{-1}$ relative to the 1958 processing; a footnote calls the 1958
values preliminary, so they are superseded. The 1963 paper adds two small corrections (air released
from the cooling water, and the neglected $(\partial i/\partial p)_T\,\mathrm{d}p$ term), both below
0.2\,kJ\,kg$^{-1}$. The stated maximum error is 6.3\,kJ\,kg$^{-1}$ (1.5\,kcal\,kg$^{-1}$).

\paragraph{Evaluation.}
Wagner and Pru{\ss} did not use these data, judging the older enthalpy measurements not good enough
(their Sec.~4.6)\cite{WagnerPruss2002}, so a comparison with IAPWS-95 is independent. The runs of 1962
and 1963 lie below IAPWS-95 by 5--7\,kJ\,kg$^{-1}$ on average, within the stated maximum error but
larger than the condensate reference (0.2\,kJ\,kg$^{-1}$ or less) and the cooling-water heat (a level of
about 0.1\,\%, or 3\,kJ\,kg$^{-1}$) together allow. In 1963 the deficit grows with pressure and
temperature, and it remains at the lowest pressures, where IAPWS-95 rests on the ideal-gas heat
capacity and the virial coefficients. The measurement is therefore likely in error, most plausibly in the
elimination of the heat losses, the one step that is not bounded. 
The data are nevertheless kept, provided that an evaluation carries, for each paper, an offset within the stated maximum
error (6.3\,kJ\,kg$^{-1}$), which covers the loss elimination as well as the condensate reference, together with the level.

\paragraph{Compilations and comparisons.}
Two bibliographic errors in the compilations are corrected here: the 1958 paper
is in issue~7, not issue~10, and the third author of the enthalpy papers is P.~G.~Prusakov.
Eleven of the values Sato \emph{et al.}\ compiled for the 1958 paper differ from the print by up to
23\,kJ\,kg$^{-1}$. Vukalovich, Zubarev and Prusakov\cite{Vukalovich1963} compare their smoothed enthalpies (their
Table~14, graphically smoothed from the 1962 and 1963 runs) with other data: Callendar and
Egerton\cite{CallendarEgerton1960} agree within $\pm2.5$\,kJ\,kg$^{-1}$, Havl\'{\i}\v{c}ek and
Mi\v{s}kovsk\'y\cite{HavlicekMiskovsky1936} lie 1.3--8.4\,kJ\,kg$^{-1}$ higher above 9.8\,MPa, and enthalpies
integrated from VTI \cp\ lie 2--13\,kJ\,kg$^{-1}$ higher.

\subsection{Enthalpy by flow calorimetry without throttling, 1963--1964}
\label{sec:mei-h2}

\paragraph{Method.}
Sheindlin and Gorbunova\cite{SheindlinGorbunova1964} used a closed loop with an
enthalpy calorimeter and a calorimeter-flowmeter, without a throttle. The method paper of
Sheindlin, Sychev, Khilal' and Gorbunova\cite{SheindlinSychev1963} gives the reduction:
$i(p,t) = i(p,t_{\mathrm{in}}) + (Q-\Sigma Q_{\mathrm{loss}})/G$, where the water entered the
calorimeter at 27--31\degC\ and its enthalpy $i(p,t_{\mathrm{in}})$ is taken from Vukalovich's 1958
tables\cite{VukalovichTables1958} (to 0.08\,kJ\,kg$^{-1}$ by the authors' estimate),
the heat losses (about 10\,\% of the input) were caught by a water jacket that acted as a
secondary calorimeter, and the flow $G$ comes from a calorimeter-flowmeter calibrated
against weighed flow at atmospheric pressure.

\paragraph{Measured and reduced values.}
The 1963 paper prints the group's 20 earlier runs at 189--398\degC\ and
200--500\,\kgf, which the 1964 paper shows only in a figure. The 1964 paper's Table~5
(17 values) is based on smoothed isobars and is not an independent data set.

\paragraph{Corrections.}
One printed entry is a misprint (333.22 for 383.22, fixed by
the authors' own table reduced to 350\degC), and one run the authors themselves reject
as too high.

\paragraph{Evaluation.}
No water heat capacity enters the flow,
but the values can still carry an offset, from the table enthalpy of the compressed inlet water near 30\degC\ (about
1\,kJ\,kg$^{-1}$ at most), and a level, from the calibrations of the calorimeter-flowmeter and the heater
power, which scale every run alike; the authors bound the enthalpy-rise error at 7.5\,kJ\,kg$^{-1}$
at the highest parameters, about 0.3\,\% of the rise. Both papers use the same apparatus, so one offset
and one level serve both.
The 20 earlier runs agree with IAPWS-95 to
4.6\,kJ\,kg$^{-1}$ rms, within the authors' stated maximum error of 9.2\,kJ\,kg$^{-1}$
at the highest parameters (7.5 from the enthalpy rise, 1.7 from the state assignment, 0.08 from the
inlet enthalpy) and their scatter of $\pm5.2$\,kJ\,kg$^{-1}$.

\paragraph{Compilations and comparisons.}
Sato
\emph{et al.} took the bar column of Sheindlin and Gorbunova as kgf\,cm$^{-2}$, so all their pressures for
that paper are 1.93\,\% low. Wagner and Pru{\ss} did not use either paper (their Sec.~4.6).

\subsection{p-v-T: three instrument lines, 1953--1977}
\label{sec:mei-pvt-overview}

MEI measured densities on three lines of apparatus, of increasing accuracy (Table~\ref{tab:mei2}).
\begin{itemize}
\item \emph{Kirillin's steel piezometer, 1953--1959} (Sec.~\ref{sec:mei-kirillin}): steam and liquid
to 650\degC\ and 93\,MPa, stated maximum error 0.1--0.25\,\%, with a liquid series to 300\degC\ at
0.06--0.08\,\%. The early series miss their stated errors near the critical region and, in 1953,
at 620--650\degC, where hydrogen from the steel wall corrupted the volumes; the 1959 re-measurements,
the 1955 points above 420\degC\ and the liquid series are category A.
\item \emph{The gold-lined piezometer, 1961--1977} (Sec.~\ref{sec:mei-pvt}): steam to 900\degC\ and
118\,MPa (1961, 1962), then to 1{,}123\,K and 200\,MPa in a smaller vessel (1977), 0.1--0.25\,\%.
All of it is category A.
\item \emph{The Tsederberg--Aleksandrov membrane piezometer, 1972--1976} (Sec.~\ref{sec:mei-alex}):
liquid, 0.03\,\% for the apparatus. The cold liquid of 1976 is category A; the near-critical
isotherms of the 1976 report are not.
\end{itemize}
The compilations carry these lines very unevenly. Because neither holds any of Kirillin's line, the liquid
series included (615 measured points), that line is evaluated here for the first time. Sato
\emph{et al.}\ carry the gold-lined line complete and the Aleksandrov densities (60 of the 61 cold-liquid
points, and the 1976 report rather than the 1974 paper it supersedes), but not Tsederberg's
ordinary-water controls. Wagner and Pru{\ss} took densities from the gold-lined line only: 95 of the
175 points of 1961 (550--650\degC) and 81 of the 148 of 1962 (750--900\degC), the hottest isotherms
of each paper. They cite the 1977 papers but carry none of their points, and carry no Aleksandrov
densities; from the same group they fitted sound speeds (61 of 195 in 1976, 14 of 60 in 1979 and
30 of 37 in 1980).

\subsection{p-v-T by Kirillin's piezometer, 1953--1959}
\label{sec:mei-kirillin}

\paragraph{Method.}
Kirillin and Rumyantsev\cite{KirillinRumyantsev1953} built the first MEI piezometer for
water and steam at high pressures and temperatures. A steel autoclave-piezometer was held
at constant temperature, the water was separated from the oil of the piston gauge by a
differential manometer, and the specific volume follows from the mass of water released
down to atmospheric pressure. Some isotherms were run in a pressure-balanced (``unloaded'')
piezometer and others in one that was not; they agreed within the stated maximum error of
0.2\,\%, and the isothermal-deformation correction stayed below 0.1\,\% of the working
volume. The later papers of the line kept this method with new vessels (below).

\paragraph{Measured and reduced values.}
Each paper prints measured specific volumes. A 1959 paper\cite{KirillinUlybin1959b} reprints all MEI specific volumes of 1950--1959,
rounded to four figures (Kirillin and Zubarev printed theirs to four figures, so for them
the reprint equals the original), and classifies them. In it the authors reject the
1953 isotherms at 388, 620 and 650\degC, the 600\degC\ isotherm above 350\,\kgf\ and three
1955 points at 375.24\degC. As a reprint it adds no data and is not used here.

\paragraph{Corrections.}
In the 1953 paper four
misprints are established from the run of the series (two of them confirmed by
handwritten notes on the copy received), and three entries remain undecided. In the 1955 paper of Kirillin and Zubarev\cite{KirillinZubarev1955} seventeen digits damaged in the copy received were read from
the reprint in Kirillin and Ulybin 1959b,\cite{KirillinUlybin1959b} which reproduces that paper's values as
printed; it also gives 396.84\,ata for the misprinted 369.84\,ata at 399.71\degC.

\paragraph{Evaluation.}
The three 1953 series give 269 measured volumes on 23 isotherms, 298--650\degC\ and
58--524\,\kgf, liquid and vapour on the subcritical isotherms. Away from the critical
region the volumes agree with IAPWS-95 within $-0.5$ to $+0.6$\,\% (10th to 90th percentile), about
three times the stated error. In the critical region (640--680\,K, 150--600\,kg\,m$^{-3}$) they lie
high by a median of 0.7\,\% (up to 1.8\,\% at the 90th percentile), and on the 388\degC\
isotherm above 25\,MPa by 0.8--2.7\,\%. One point
lies at the saturation pressure, inside the two-phase region.

Kirillin and Ulybin\cite{KirillinUlybin1958} repeated three near-critical isotherms
(368.82, 400 and 410\degC, 103--494\,ata (10.1--48.4\,MPa), 29 points) after measuring how the volume of
the manometer spring changes with its reading. They state that pressure and temperature
were checked on the saturation curve to a mean error of 0.05\,\% but give no uncertainty
for $v$, and they find the 1953 values reliable within 0.2\,\% outside a few states, a judgment their
later papers revise.\cite{KirillinUlybin1959a,KirillinUlybin1959b} Against
IAPWS-95 the 368.82\degC\ liquid lies 0.2\,\% high, the 400\degC\ isotherm 1.0--2.1\,\%
high above 290\,ata (28.4\,MPa) and the 410\degC\ isotherm $-0.3$ to $+0.6$\,\%; two points sit at the
saturation pressure. Both papers are for comparison only, and their range is covered by
Rivkin's VTI data and by the later MEI line.

Kirillin and Zubarev\cite{KirillinZubarev1955} carried the method to 950\,ata (93.2\,MPa) with a new
bomb (422.91\,cm$^3$ at room temperature) and a Zhokhovsky piston gauge (0.05\,\%): 133 points
on nine isotherms at 375--500\degC\ and 76--953\,ata (7.5--93.5\,MPa), with 399.60\degC\ measured twice and the
two runs agreeing within 0.1\,\%. They state a maximum error of 0.1--0.2\,\% in most cases,
larger near the critical region. At
420--500\degC\ the volumes agree with IAPWS-95 within $-0.24$ to $+0.29$\,\%, as Rivkin's
volumes and the 1961 MEI volumes do at the same states. At 375--400\degC\ and above 22\,MPa
they lie high by $+0.3$ to $+0.5$\,\% (medians by pressure band), where Rivkin's volumes and
the 1961 MEI volumes agree with IAPWS-95 within 0.1\,\%. The offset persists to 90\,MPa, well
outside the near-critical region that the authors exempt, and is two to four times the stated
error, so these five series (68 points) are for comparison only. The authors' 1959 summary lists the
three highest-pressure points at 375.24\degC\ (810--919\,ata, 79.4--90.1\,MPa) among the values judged
insufficiently accurate. The 62 points at 420--500\degC\ are suitable for reference-level
evaluation at the stated uncertainty, in a range that the 1961 MEI data also cover.

In 1959 Kirillin and Ulybin re-measured the high-temperature range in a new piezometer
of the same 1Kh18N9T steel. At 600, 620 and 650\degC\ and 70--506\,ata (6.9--49.6\,MPa) (27 points, stated
maximum error 0.25\,\%)\cite{KirillinUlybin1959a} they found the 1953 volumes up to 0.75\,\%
too high at 620 and 650\degC, and they traced the error to hydrogen released by the
reaction of water with the steel wall, which raises the measured pressure and falsifies
the mass of water. A second paper\cite{KirillinUlybin1959c} adds 70 points at 500--620\degC\
up to 717\,\kgf\ and a new 388\degC\ isotherm (10 points, 133--500\,\kgf) to replace the
1953 one (stated maximum error 0.2\,\%). The 600 and 620\degC\ isotherms repeat the first
paper within 0.1\,\% after long heating, which shows that hydrogen formation was negligible
in the new apparatus. Against IAPWS-95 both sets lie between $-0.4$ and $+0.1$\,\%, with a
small negative level ($-0.1$ to $-0.3$\,\%) at 520--600\degC; on the 388\degC\ isotherm the
three points at 24.4--28.1\,MPa, where the volume changes steeply with pressure, depart by
$-0.9$ to $-3.6$\,\%. These three points do not carry an error of their own, because at the measured density the
whole isotherm lies 0.4--0.5\,\% low in pressure. The 500\degC\ isotherm, measured on the same
gauge, agrees within 0.03\,\% and excludes a level error in the pressures, whereas a temperature offset
of 0.25--0.4\,K, within the spread of the other isotherms and about the authors' 0.05\,\% check
on the saturation curve\cite{KirillinUlybin1958}, accounts for the low pressures. Near the critical
temperature the pressure at fixed density changes about four times faster with temperature
than at 550\degC, and on the steep states the density magnifies the offset further. With
$u(T) \approx 0.3$\,K in the weighting the three points agree with the rest of the isotherm. Two clearly printed entries
lie off their isotherms by 0.3--0.5\,\% and are kept for comparison. The remaining 105 points
are suitable for reference-level evaluation at the stated uncertainty.
Vukalovich, Zubarev, Aleksandrov and Kalinin\cite{VukalovichZubarevAleksandrovKalinin1959}
applied the method to the liquid, at 50--300\degC\ and up to 1{,}231\,\kgf\ (77 points).
The welded piezometer of 1Kh18N9T stainless steel held 340.37\,cm$^3$ at 20\degC; its
thermal expansion is taken from mean linear coefficients and its pressure dilation from
Lam\'e's formula (0.187\,\% at 300\degC\ and the highest pressure). Pressure was read on a
Zhokhovsky piston gauge with a special differential manometer (0.05\,\%), temperature on two
standard platinum thermometers calibrated at the Moscow Institute of Measures, and the
released water was weighed twice. The stated maximum error of $v$ is 0.06--0.08\,\%. Repeat
isotherms at 100 and 150\degC\ agree to 0.02--0.05\,\%, as the authors report, and the
whole set agrees with IAPWS-95 to 0.046\,\% rms. One entry (50\degC, 225.51\,\kgf) is out of
sequence by 0.12\,\% and is not used. The remaining 76 points are suitable for
reference-level evaluation at the stated uncertainty, which is larger than that of the
modern liquid data. This paper links Kirillin's method to the gold-lined
apparatus of 1961. Grigor'ev \emph{et al.}\cite{Grigoryev1974} cite it together with the
author's abstract of Kalinin's candidate dissertation (Moscow, 1960); Kalinin is a co-author
of the paper, and the abstract, which could not be obtained, is taken to report the same
measurements.

\paragraph{Compilations and comparisons.}
Neither compilation carries any of this line (Sec.~\ref{sec:mei-pvt-overview}). Rivkin and Akhundov found
Kirillin's 1953 volumes 0.5--2.0\,\% high at 225--380\,\kgf\ (Sec.~\ref{sec:vti-pvt}), as the comparison with IAPWS-95 above confirms.

\subsection{p-v-T by gold-lined piezometer, 1961--1977}
\label{sec:mei-pvt}

\paragraph{Method.}
The apparatus follows Kirillin's method\cite{Vukalovich1961}. The piezometer was a
cylinder of EI-617, the Inconel-type nickel-base superalloy also used by Rivkin (outer
diameter 150\,mm, bore 32\,mm), gold-plated inside and lined with a pressed-in
cylinder of 99.99\,\% gold. Its volume, found by weighing the water discharged, was
166.17\,cm$^3$. A Poulter-type tubular differential manometer, read by telescope,
separated it from the pressure system, and pressure was read on Zhokhovsky piston
gauges of class 0.05\,\%. Repeat isotherms were run 2--6 months apart. In 1962 the
volume was re-measured after each isotherm, and it grew by 0.19\,\% after 850\degC\ and by
1.08\,\% after 900\degC, and no higher temperature was attempted\cite{Vukalovich1962}. Zubarev, Prusakov and Barkovskii\cite{Zubarev1977a,Zubarev1977b} extended the line
to 200\,MPa and 1{,}123\,K with a gold-lined piezometer of about 40\,cm$^3$ made of
EP-109, a nickel-base superalloy in the class of the Ren\'e, Waspaloy and Inconel alloys,
on IPTS-68.

\paragraph{Measured and reduced values.}
The tables print $v$ at the measured $t$ (measured), $v$ at a round $t$ (derived) and
$z$ (computed). In the 1962 table the last row of the second 750\degC\ isotherm
(1{,}192.9\,\kgf, 3.375\,cm$^3$\,g$^{-1}$) repeats the 748.2\degC\ point reduced to
750\degC, so it is not a separate measurement, although both compilations list it.

\paragraph{Corrections.}
One value of the second 1977 paper\cite{Zubarev1977b} is misprinted in the translation: 12.814\,cm$^3$\,g$^{-1}$ at
923.15\,K and 29.505\,MPa, where the Russian original and the compilation of Sato \emph{et al.}
have 12.844. With 12.814 the two series at 923\,K would differ by 0.17\,\% at 30\,MPa, against
the 0.03--0.05\,\% the authors state, whereas with 12.844 they agree.

\paragraph{Evaluation.}
All 434 measured points of this line are suitable for reference-level evaluation.

\paragraph{Compilations and comparisons.}
The compilations' coverage is given in Sec.~\ref{sec:mei-pvt-overview}. The 1961 and 1962 data entered the reference values of the new Vukalovich tables, and Vukalovich, Trakhtengerts and Spiridonov\cite{Vukalovich1967} derived second and
third virial coefficients from these data.

\subsection{The Aleksandrov group, 1972--1980}
\label{sec:mei-alex}

\paragraph{Method.}
Aleksandrov, Khasanshin and Larkin\cite{Alexandrov1976a} measured 61 densities from $-9$ to 5\degC\ and 5 to
100\,MPa in the constant-volume piezometer of Tsederberg, Aleksandrov and Khasanshin\cite{Tsederberg1972}, which was
separated from the pressure system by a membrane differential manometer. The densities are corrected for the ballast volume and for
thermal deformation.

The sound speeds were measured on one apparatus in three parts: 195 values at $-3$ to 374\degC\ up to 70\,MPa
(Aleksandrov and Larkin 1976\cite{AlexandrovLarkin1976}), 60 at $-7$ to 150\degC\ and 50 to 100\,MPa (Aleksandrov and
Kochetkov 1979\cite{AlexandrovKochetov1979a}), and 37 at 200--400\degC\ and 40 to 100\,MPa (Aleksandrov and Kochetkov
1980\cite{AlexandrovKochetov1980}). The method is pulse superposition between two quartz transducers held apart by a
tube of known length, $w = 2F\,l_{p,t} - \Delta w_{\mathrm{diff}}$, with the repetition frequency $F$ at coincidence of
the once-transmitted and twice-reflected pulses, a diffraction correction, and the tube length corrected for
temperature and pressure (fused quartz, 98\,mm, to 250\degC\ and Kh18N10T steel, 41\,mm, above in 1976; steel, about
40\,mm, in 1979 and 1980).

\paragraph{Measured and reduced values.}
The 96 specific volumes at 150--380\degC\ that Aleksandrov and Larkin published in 1974\cite{AlexandrovLarkin1974}
(IPTS-48) are superseded by the authors' 1976 report to IAPS Working Group~I\cite{Alexandrov1976b} (IPTS-68), which
recalculates them state for state after a calculation error. On the 340--380\degC\ isotherms every pressure up to
51\,MPa is lowered, 50 of them by 0.072\,\%; five specific volumes at 360\degC\ are raised by up to 0.04\,\%; and
handwritten corrections on the 380.077\degC\ isotherm restore the 1974 values. The 1974 values are therefore category W.

\paragraph{Corrections.}
Three misprints are
corrected (1447.10 $\to$ 1547.10\,m\,s$^{-1}$ in 1976, and the pressures 38.34 $\to$ 88.34\,MPa in 1979 and 49.91
$\to$ 59.91\,MPa in 1980), and two digits broken in both editions of the 1976 table are read from the table itself:
1452.03\,m\,s$^{-1}$ at $-3$\degC\ and 40.254\,MPa, which lies on the trend of its isotherm, and 25.569\,MPa at
370.077\degC, a set pressure repeated on the neighbouring isotherms.

\paragraph{Evaluation: densities.}
No uncertainty is stated for the 61 cold-liquid densities, but the apparatus paper, on heavy water, states 0.03\,\%
maximum in $v$, and its 15 control points on ordinary water at 120 and 150\degC\ agree with IAPWS-95 to $-0.005$ to
$+0.015$\,\%, and the 1976 densities agree with Kell and Whalley\cite{KellWhalley1975} at 0\degC\ to 0.005\,\%. Fifty-five of the states are stable liquid and six are supercooled liquid, at pressures below the
melting pressure of ice~Ih, although the compilations label them all metastable. All 61 are single-phase
liquid and category A, with no nuisance. Of the 1976
report, the 150\degC\ isotherm (6 points) is category A; the near-critical isotherms (90 points) are inconsistent with
the other near-critical p-v-T data beyond any stated uncertainty and are category C.

\paragraph{Evaluation: sound speeds.}
The 1976 paper states 0.008\,\% at atmospheric pressure and, at high pressure, at most 0.01--0.015\,\% up to
100\degC, 0.02\,\% up to 250\degC\ and 0.015--0.020\,\% above, without the errors of the state, and repeated starting states
agree to 0.005\,\%. The temperature was held to $\pm0.003$\degC\ and pressures were set by piston gauges of class 0.02
(to 6\,MPa) and 0.05 (above). The atmospheric values agree with Del Grosso and Mader\cite{DelGrossoMader1972} to within
0 to $+0.007$\,\%, and the difference from the equation of Kell and Whalley\cite{KellWhalley1975}, based on the speeds
of Barlow and Yazgan\cite{BarlowYazgan1967}, grows with pressure to 0.05--0.06\,\% at 70\,MPa. The 1979 and 1980 papers
state 0.02--0.03\,\% rms, also without the state. The 1980 paper adds the state errors: a temperature uncertainty of
0.03--0.04\degC\ gives 0.03\,\% at 200\degC\ and from 0.1\,\% (50\,MPa) to 0.02\,\% (100\,MPa) at 374\degC, and a
pressure uncertainty of 0.05\,\% gives up to 0.005\,\% at 200\degC\ and 0.024--0.08\,\% at 374\degC, but these statements
stop at 374\degC. The authors find no dispersion at 3\,MHz (1976) or 5.6\,MHz (1980). Temperatures are on IPTS-68 in
1976 and 1980, whereas the 1979 temperatures are round Kelvin values without a stated scale.

Of the 1976 values, five within 0.6\,MPa of the saturation or critical pressure at 350--374\degC
are category S and the rest A, and all 60 values of 1979 are A. Of the 1980 values, the 400\degC\ isotherm, beyond the
range of the stated uncertainties, and one point at 647.15\,K and 40.29\,MPa, which is in neither compilation and lies
4\,\% below IAPWS-95, are category C, and the rest A.

Because every speed is proportional to the length of the
separating tube, an error in that length is a level on all the speeds measured with one tube: one level for the
1976 quartz tube, and one for the steel tube, which are taken to be the same tube in 1976 (above 250\degC), 1979 and
1980; the prior of each is $0\pm0.02$\,\%, the authors' stated error. The pressure correction of the length is known
to 0.01--0.015\,\%, which gives a level linear in pressure shared by the three papers, prior $0\pm0.015$\,\% at
70\,MPa. The expansion coefficient of the steel was known to 2--3\,\% in 1976 (in 1979 and 1980 it was measured on
the tube itself), which gives a level linear in temperature on the 1976 steel-tube points, prior $0\pm0.015$\,\% at
374\degC. These allowances are small against the departures from IAPWS-95, which are systematic by isotherm: on
average $-0.02$ to $-0.08$\,\% at $-3$ to 5\degC, $-0.02$ to $-0.06$\,\% at 130--200\degC\ and $+0.11$ to $+0.16$\,\% at
350--374\degC\ in 1976, up to ten times the stated error. Since the nuisances cannot absorb them, what remains is either
an error of IAPWS-95, which the 1980 speeds of the same laboratory and the Taganrog speeds above 450\degC\ also
suggest at high temperature, or an error of state, which the stated uncertainties leave out.

\paragraph{Compilations and comparisons.}
The compilations' coverage of the densities and sound speeds is given in Sec.~\ref{sec:mei-pvt-overview}. Sato \emph{et al.} copy the set pressure 25.569\,MPa at 370.077\degC\ as 25.560.

% ===========================================================================
\section{The Dagestan Branch of the Academy of Sciences: isochoric heat capacity, 1957--1975}
\label{sec:dagestan}

The Department of Physical Thermodynamics of the Dagestan Branch, AN SSSR, in
Makhachkala built the largest isochoric heat-capacity record of its time: 1{,}030
points in the 1969 monograph, 287--1{,}075\,K\cite{Amirkhanov1969}. Its single-phase
liquid values carry a pressure-dependent error, reaching $-7.8$\,\% near 90\,MPa, that
the authors did not identify. None of the single-phase Dagestan \cv\ values except one
is recommended for reference-level evaluation. Two-phase values well inside the dome
agree with IAPWS-95 to 0--2.4\,\%.

\paragraph{People.}
Kh.~I.~Amirkhanov, also an Academician of the Azerbaijan Academy of Sciences, led the
department. A.~M.~Kerimov did the near-critical work and defended his thesis at
Azneftekhim, Baku, in 1964; G.~V.~Stepanov and B.~G.~Alibekov were co-authors of the
monograph, which Vukalovich edited. The same calorimeter design continues in papers of
the 1990s and 2000s from Makhachkala\cite{Abdulagatov1998,Polikhronidi2001}.

\paragraph{Method.}
A semiconducting layer of Cu$_2$O, 1.5--2.5\,mm thick, filled the gap between two
coaxial spheres. It served at once as the thermocouple of the adiabatic shield (about
1\,mV\,K$^{-1}$), as thermal insulation, and as the medium that transmitted pressure to
a strong outer shell; the design dates from 1948. The inner vessels were stamped from
sheet 1Kh18N9T (AISI~321 equivalent) or Kh23N18, a heat-resistant austenitic
chromium--nickel steel (23\,\% Cr, 18\,\% Ni) close to AISI~310, 0.5--0.8\,mm thick;
some were of platinum, 0.5\,mm thick. They held 400--420\,cm$^3$, inside a 10--20\,mm
outer shell, and some liquid isochores reach 1{,}200 technical atmospheres. The water
equivalent was 25--30\,cal\,K$^{-1}$ for steel (10--20\,\% of the total) and 13.6 and
14.5\,cal\,K$^{-1}$ for platinum, calibrated with water, nitrobenzene and air. Pt
resistance thermometers and Pt--PtRh thermocouples made at VNIIFTRI and calibrated at
VNIIK were read on an R308 precision DC potentiometer (class 0.002). The sample was
triple-distilled, degassed water. The working equation is
\begin{equation}
c_v = \frac{1}{m}\left(\frac{0.239\,IVt}{\Delta T} - A\right),
\end{equation}
with heating steps from 0.08\degC\ near $T_c$ to 5\degC\ at 600--800\degC; near $T_c$
one kelvin took 10--12\,h. A correction for non-isochoric heating (1--1.5\,\% for steel,
0.6--0.9\,\% for platinum) is subtracted, while the elastic expansion of the vessel
under pressure is neglected. The book does not define the factor 0.239, which weakly suggests the thermochemical
calorie. The stated error is 1.5--2\,\% to 500\degC,
3\,\% at 800\degC, up to 4\,\% where derivatives vary sharply, and 4--5\,\% for the
steel vessel above 650\degC.

\paragraph{Corrections.}
The results from the first two vessels, made of St3 (a plain low-carbon structural
steel, comparable to AISI~1020), were re-checked in a stainless vessel and ``rejected
by the authors as inaccurate''\cite{Amirkhanov1969}. Kerimov\cite{Kerimov1968}
states that the 1962 data are up to 4\,\% too high on three vapour isochores, and that
the 1963 data may carry a temperature-dependent systematic error.

\begin{table}[!htbp]
\centering
\caption{Dagestan \cv\ papers. Assessment as in Table~\ref{tab:categories}.}
\label{tab:dagestan}
\small
\begin{tabular}{p{0.22\linewidth}p{0.27\linewidth}p{0.08\linewidth}p{0.2\linewidth}p{0.13\linewidth}}
\toprule
Paper & Content & Values & Stated uncertainty & Assessment \\
\midrule
Amirkhanov \& Kerimov 1962\cite{AmirkhanovKerimov1962} & \cv\ on the vapour boundary curve at nominal $T = 300$--370\degC & 10 & 2\,\% (liquid, two-phase), 3\,\% (vapour) & C \\
Kerimov 1968\cite{Kerimov1968} & 14 near-critical isochores ($v = 2.5$--3.8\,cm$^3$\,g$^{-1}$) and 3 vapour isochores & 210 & 2.5\,\%; scatter 4--5\,\%; 10\,\% within 0.3\degC\ of $T_c$ & C 166, S 44 \\
Amirkhanov \emph{et al.} 1969\cite{Amirkhanov1969}, Tables I--II & 16 + 3 isochores & 1{,}030 & 1.5--2\,\% to 500\degC, 3\,\% at 800\degC, 4\,\% near $T_c$ & C 1{,}014, S 16 \\
Amirkhanov \emph{et al.} 1969, Table III & saturation $c_v'$, $c_v''$ & 108 & not stated & D \\
Kerimov \& Alieva 1975\cite{KerimovAlieva1975} & steam, 7 isochores 20--50\,cm$^3$\,g$^{-1}$, to 600\degC & 315 & 2\,\% & C 310, S 4, A 1 \\
\bottomrule
\end{tabular}
\end{table}

\paragraph{Evaluation.}
With steps of 0.16--0.5\,K the step mean and the point value differ by less than
0.05\,\%, except within 0.5\,K of the phase transition. Step averaging therefore does
not explain the deviations. The printed jump lies within $-0.43$ to $+0.35$\,K of the
IAPWS-95 saturation temperature on every isochore. On the liquid isochores
$v = 1.1275$--1.639\,cm$^3$\,g$^{-1}$ the deviation from IAPWS-95 correlates with
pressure ($r = -0.86$, 155 values). The median deviation is $+0.8$\,\% below 10\,MPa,
$-2.5$\,\% at 30--60\,MPa ($-3.8$ to $-0.8$\,\%, 10th to 90th percentile) and $-5.6$\,\% at
75--95\,MPa ($-6.4$ to $-3.5$\,\%; lowest $-7.8$\,\%). On the vapour isochores ($\rho = 46$--143\,kg\,m$^{-3}$) the values lie above
IAPWS-95 by a median of 1.3\,\%, most at 550--650\,K (2--4\,\%) and falling through zero near 950\,K; the steam
values of Kerimov and Alieva show the same excess (median 1.9\,\%, 2.5--3\,\% at 550--700\,K).

In the same region, $c_v = c_p\kappa_S/\kappa_T$ is fixed to about
1\,\% by mutually consistent independent measurements: the VTI heat capacities\cite{SirotaGrishkov1966}, the Aleksandrov
and Kochetkov sound speeds\cite{AlexandrovKochetov1980} and modern densities to
100\,MPa. Errors in density or mass are excluded, because they would
need to reach 35--75\,\%. Neglecting the elastic expansion of the vessel would make the values too high rather than too low, and the later
calorimeters of the same design\cite{Abdulagatov1998,Polikhronidi2001}, which correct for it (up to $\pm2$\,\%), also
depart from IAPWS-95 by several per cent. Because the published record cannot identify the
source of the error, it is not pursued further here, and the data are kept for comparison
only.

\paragraph{Compilations and comparisons.}
Sato \emph{et al.} rated all Dagestan \cv\ category B\cite{Sato1991}. Wagner and
Pru{\ss} found inconsistencies of up to 20\,\% between data sets and 5\,\% within one,
used none of them, and noted that near-critical temperatures of the 1969 data had
been ``considerably'' adjusted through the scaled equation of Levelt Sengers
\emph{et al.}\cite{WagnerPruss2002,LeveltSengers1983}. Amirkhanov and Kerimov quote
the critical point as 373.95\degC\ and 3.23\,cm$^3$\,g$^{-1}$\cite{AmirkhanovKerimov1962};
Kerimov gives \cv\ at the critical point as 24\,kJ\,kg$^{-1}$\,K$^{-1}$ (5.7\,kcal\,kg$^{-1}$\,K$^{-1}$), with a
total error of about 10\,\% within 0.3\,K of $T_c$\cite{Kerimov1968}.

% ===========================================================================
\section{Baku: the Azerbaijan Institute of Oil and Chemistry, 1964--1979}
\label{sec:baku}

Baku contributed no independent measurement line in this period. It housed the second
Rivkin piezometer, which supplied 84 of the 106 points of Rivkin \emph{et al.} 1966 on
five isotherms between 373.99 and 374.95\degC\cite{Rivkin1966}, and it was where
Kerimov took his degree. Kerimov's 1964 thesis contains the saturated-liquid \cv\
shown by Wagner and Pru{\ss}; the 1969 monograph carries the same values.

Mamedov's 1979 paper\cite{Mamedov1979} is a correlation,
$u = u_s' + B(\rho - \rho_s)$, with densities from the author's own equation of state.
Its Table~1 reprints Aleksandrov and Larkin's 1976 speeds of sound\cite{AlexandrovLarkin1976},
rounded, beside the fitted values. All 83 values carried by Wagner and Pru{\ss} as
``Mamedov 1979'', with an uncertainty of 0.5\,\%, are rounded copies of Aleksandrov and
Larkin and are not independent. The paper also contains 13 misprints.

% ===========================================================================
\section{Ural Polytechnic Institute: superheated water, 1971--1979}
\label{sec:ural}

V.~P.~Skripov's school, with V.~N.~Chukanov and V.~N.~Evstefeev, at the S.~M.~Kirov
Ural Polytechnic Institute, Sverdlovsk, and later the Ural Science Centre, measured
liquid water beyond the saturation line\cite{ChukanovSkripov1971,Evstefeev1977,Evstefeev1978,Evstefeev1979}.
These are the only Soviet metastable-liquid data of the period, and they are
collected in Skripov \emph{et al.}\cite{Skripov1988}, whose tables agree with the
original papers in all 200 values.

\paragraph{Method: densities.}
Chukanov and Skripov used a glass piezometer made of rod-thermometer glass, closed by
mercury, of 231.27\,mm$^3$ working volume, with the meniscus read on a KM-6
cathetometer. Pressure was applied by CO$_2$ over the mercury and read on three
standard spring gauges. The water was purified by the procedure used for isotope
analysis. Densities follow from the change in the water volume along an isotherm, added to the
saturated-liquid density at that temperature from the 1969 tables of Vukalovich, Rivkin and Aleksandrov\cite{VukalovichRivkinAleksandrov1969}. This tie accounts for 0.04\,\% of the stated 0.07\,\% uncertainty. Evstefeev \emph{et al.} pressure-balanced (``unloaded'') the working part of the
piezometer, so that no correction for its elastic dilation was needed. 

\paragraph{Method: sound speeds.}
Evstefeev \emph{et al.}\cite{Evstefeev1979} measured speeds of sound by a pulse method over a
fixed acoustic path in a Pyrex cell with X-cut quartz transducers (5\,MHz, pulses of
0.1\,$\mu$s), reading the delay to $10^{-8}$\,s on a Ch3-34A counter. What they measured was the
change of the transit time with pressure along an isotherm, not the transit time itself. Two
quantities needed to turn that change into speeds are taken from the reference equation of
Aleksandrov \emph{et al.}\cite{AlexandrovLarkinMatveevErshova1977}, a fit to the stable-liquid
speeds of Aleksandrov and Larkin\cite{AlexandrovLarkin1976} (their 1977 paper\cite{AlexandrovLarkin1977}, also cited by Evstefeev \emph{et al.}, gives speeds in heavy water only):
\begin{itemize}
\item the path length $l$, from the transit-time difference between two stable states whose
speeds $w_1$ and $w_2$ are given by the equation, $\Delta\tau_{12} = l/w_1 - l/w_2$; in most
runs the two states lie on the same isotherm at different pressures (the underlined points of
their Table~1, where the printed value equals the equation by construction), otherwise on two
isotherms about 10\,K apart with the thermal expansion of the cell (0.003\,\%) allowed for;
\item the starting speed, the equation's value $w_s$ at saturation, from which each metastable
speed follows as $w = [1/w_s - \Delta\tau/l]^{-1}$, with $\Delta\tau$ the change of transit time
from the saturation state.
\end{itemize}
The authors take $l$ as constant along an isotherm because the cell is ``unloaded'': it sat
inside the pressure medium, with the same pressure inside and out, so its wall carried no
pressure difference and did not dilate. It was still compressed hydrostatically. With the bulk
modulus of borosilicate glass (about 35\,GPa) the path shortens by about $10^{-5}$ per MPa, or
0.01\,\% at their highest pressure of 10\,MPa, which the authors neglect; it is small against
their stated total error of 0.2\,\%. Path lengths measured on cells cut open after use agreed with
those derived from the equation within that 0.2\,\%. Temperature was read with a
copper--constantan thermocouple calibrated against a standard platinum thermometer (about 0.1\,K),
and pressure on MP-60 and MP-600 dead-weight piston manometers (ranges 60 and 600\,\kgf; classes
0.02 and 0.05). The 1978 isotherms\cite{Evstefeev1978} were measured in the same way and are taken from Table~5.3 of Skripov \emph{et al.}\cite{Skripov1988}.

\begin{table}[!htbp]
\centering
\caption{Ural papers. Assessment as in Table~\ref{tab:categories}.}
\label{tab:ural}
\small
\begin{tabular}{p{0.26\linewidth}p{0.27\linewidth}p{0.13\linewidth}p{0.13\linewidth}p{0.12\linewidth}}
\toprule
Paper & Range & Points & Stated uncertainty & Assessment \\
\midrule
Chukanov \& Skripov 1971\cite{ChukanovSkripov1971} & $\rho$, 139--231\degC, to 4.0\,MPa; 14 of 33 isotherms tabulated & 179 & $\le 0.07$\,\% & A \\
Evstefeev \emph{et al.} 1977\cite{Evstefeev1977} & $\rho$, 232--300\degC; 8 of 30 isotherms tabulated & 56 & $\le 0.05$\,\% (relative) & A 18, S 37, C 1 \\
Evstefeev 1978\cite{Evstefeev1978} & $w$, 160--290\degC & 56 & $\approx 0.2$\,\% (stated for the series in 1979) & A 15, S 33, C 8 \\
Evstefeev \emph{et al.} 1979\cite{Evstefeev1979} & $w$, 150--300\degC & 53 & $\approx 0.2$\,\% & A 16, S 25, D 12 \\
\bottomrule
\end{tabular}
\end{table}

\paragraph{Evaluation.}
The Ural measurements are precise, however their anchors are less certain. Both lines measured changes along an
isotherm with their absolute level based on an outside source. The densities are measured changes added to
the saturated-liquid density of the 1969 tables\cite{VukalovichRivkinAleksandrov1969}. The sound speeds are changes
of transit time, turned into speeds with a path length and a starting speed from the 1977
equation of Aleksandrov \emph{et al.}\cite{AlexandrovLarkinMatveevErshova1977}. On each isotherm
the superheated points deviate from IAPWS-95 by the same amount as the stable points: within
0.04\,\% on most sound-speed isotherms (0.07\,\% at 290\degC\ in 1978 and 0.11\,\% at 300\degC\ in
1979) and within 0.02\,\% for the densities. The deviation is a property of the isotherm, its level,
not of the metastable state, so the shape of each metastable isotherm is well determined and its
level is only as good as its anchor. With the level treated as
below, the stable-liquid values are suitable for reference-level evaluation. The reported twelve anchor
points in the 1979 paper equal the equation by construction and are thus derived (D).

\paragraph{Evaluation: the sound-speed anchor.}
The equation reproduces Aleksandrov and Larkin's speeds within 0.035\,\% on their isotherms, but
between their 250 and 300\degC\ isotherms it swings to $-0.45$\,\% from IAPWS-95 at 270\degC. The
values Evstefeev \emph{et al.} print as the equation's add a second error: they agree with it at
210--270\degC\ (to $+0.02$\,\%) but lie 0.37, 0.06 and 0.15\,\% below it at 150, 180 and 300\degC,
for a reason not given. At the anchor states the printed anchors therefore depart from IAPWS-95 by
$-0.09$ to $-0.49$\,\% (by isotherm: $-0.43$ at 150\degC, $-0.17$, $-0.11$, $-0.09$, $-0.49$ and
$-0.33$\,\% at 180--300\degC), whereas Aleksandrov and Larkin's measured speeds lie within $-0.08$
to $-0.19$\,\% of IAPWS-95 at the same states. The stable-region points of the 1978 isotherms lie
$-0.07$ to $-0.78$\,\% from IAPWS-95.

\paragraph{Recommended treatment.}
Because the level of each isotherm is borrowed, it carries no information about water and should
not enter an evaluation. Each isotherm is therefore anchored to the equation of state being fitted,
and the Ural data supply only its shape. For the densities the anchor is the saturation state, which
every isotherm brackets: the isotherm at its saturation pressure is set equal to the surface's
saturated-liquid density at that temperature, in place of the 1969 table value. The tie error
belongs to each isotherm rather than to each paper, because the table value differs with
temperature; near saturation the printed isotherms lie $-0.02$ to $0.00$\,\% (Chukanov and Skripov)
and $0.00$ to $+0.04$\,\% (Evstefeev \emph{et al.}) from IAPWS-95, within the 0.04\,\% the authors
assign to the tie. For the sound speeds the anchors are the states at which the equation entered:
the two stable states that fix the path length and the saturation state that fixes the starting
speed. Each isotherm is scaled to match the surface there; for the 1978 isotherms, whose anchors are
not printed, the stable-region points stand in for them. One factor per isotherm suffices, since the
superheated points follow the stable ones to 0.04\,\%; an error in the path length alters the shape
only in proportion to each point's difference in speed from the starting speed. The anchoring
removes the equation's swing and the unexplained offsets of the printed anchors, and it needs
neither the 1969 tables nor the equation. Aleksandrov and Larkin's measured speeds enter an
evaluation in their own right, so the surface at the anchor states already reflects them. The
entries are in Table~\ref{tab:nuisances}.

\paragraph{Compilations and comparisons.}
Sato \emph{et al.}\ carry all four papers, with 123 of the 179 densities of Chukanov and Skripov (their
Table~1), and rate them category B\cite{Sato1991}; Wagner and Pru{\ss} did not use them. Chukanov and Skripov
compared six isotherms with the international equation of the 1969 tables and found agreement within
0.03\,\% in both stable and superheated states.

% ===========================================================================
\section{Other groups, 1968--1984}
\label{sec:other}

Nine smaller groups add about 960 values (Table~\ref{tab:other}). None of them built a line of apparatus as VTI and
MEI did: most published one or two papers from one installation, and most of their values reached the international
community only through the database of Sato \emph{et al.}\cite{Sato1991}. Most are described
briefly in Sec.~\ref{sec:othersmall}. The exception is the
Taganrog sound speeds of Erokhin and Kal'yanov, the most extensive Soviet measurements of the speed of sound near
and above the critical temperature (Sec.~\ref{sec:taganrog}): because none of them entered the IAPWS-95 data set, they test that formulation
independently, and they depart from it systematically.

\begin{table}[!htbp]
\centering
\caption{Other Soviet groups. Assessment as in Table~\ref{tab:categories}.}
\label{tab:other}
\small
\footnotesize
\begin{tabular}{p{0.13\linewidth}p{0.16\linewidth}p{0.24\linewidth}p{0.06\linewidth}p{0.19\linewidth}p{0.12\linewidth}}
\toprule
Group & Paper & Measurement & Values & Stated uncertainty & Assessment \\
\midrule
Grozny Oil Institute & Grigor'ev \emph{et al.} 1974\cite{Grigoryev1974} & $\rho$, two piezometers, 20--360\degC, to 83.4\,MPa; 9 $p_s$ & 132 & $v$ 0.018--0.043\,\% limiting (0.11\,\% at low density) & A 81, C 38, S 13 \\
Taganrog Pedagogical Institute & Erokhin \& Kal'yanov 1979\cite{ErokhinKalyanov1979} & $w$, interferometer 0.48--6.4\,MHz, critical region & 239 & 0.04--0.3\,\% instrumental; 1.1--1.9\,\% with the state near $T_c$ & A 14, C 6, S 219 \\
Taganrog & Erokhin \& Kal'yanov 1980\cite{ErokhinKalyanov1980} & $w$, 375--500\degC\ isotherms, 0.48\,MHz & 219 & 0.03--0.1\,\% instrumental & A 46, C 173 \\
Inst.\ Phys.\ Chem., AN SSSR & Zheleznyi 1969\cite{Zheleznyi1969} & supercooled $\rho$ to $-34$\degC, capillary dilatometry (relative) & 36 & $\pm0.0003$\,g\,cm$^{-3}$ & D \\
VNIIFTRI & Borzunov \emph{et al.} 1970/1974\cite{Borzunov1970,Borzunov1974} & $\rho$ by hydrostatic weighing to 905\,MPa, 20--65\degC & 48 + 67 & not stated (method $0.5\times10^{-4}$\,g\,cm$^{-3}$ max) & D 48 (1970); A 44, C 23 (1974) \\
--- & Anisimov \emph{et al.} 1972\cite{Anisimov1972} & \cp\ to $-7.5$\degC, adiabatic calorimeter (figure only) & 59 & $\le0.1$\,\% & C \\
--- & Novikov \& Avdonin 1968\cite{NovikovAvdonin1968} & $w$, saturated and superheated steam & 149 & 1\,\% (saturation), 0.5\,\% (superheated) & A 140, D 9 \\
--- & Stasenko \emph{et al.} 1984\cite{Stasenko1984} & $(\partial T/\partial p)_S$, 295--495\,K & 12 & 2\,\%; reproducibility 0.1\,\% & A 10, C 2 \\
Shock-wave groups & Podurets \emph{et al.} 1972\cite{Podurets1972} & Hugoniot point at 1{,}425\,GPa & 1 & $\rho$ $\pm3$\,\% & A$^\ast$ \\
Shock-wave groups & Volkov \emph{et al.} 1980\cite{Volkov1980} & Hugoniot at 94--95\,GPa & 2 & wave speeds per point (95\,\%) & A \\
\bottomrule
\multicolumn{6}{p{0.95\linewidth}}{\footnotesize $^\ast$ As re-reduced by Knudson \emph{et al.}\cite{Knudson2012}.}
\end{tabular}
\end{table}

\subsection{Taganrog: sound speeds by acoustic interferometry, 1979--1980}
\label{sec:taganrog}

Erokhin and Kal'yanov\cite{ErokhinKalyanov1979,ErokhinKalyanov1980} give the only measurements that fix the depth and
position of the sound-speed minima of water above $T_c$. On the 450 and
500\degC\ isotherms the speeds are of reference quality and lie 0.3--0.4\,\% above IAPWS-95, whereas on the six isotherms
from 375 to 426\degC\ they depart from IAPWS-95 by 0.5--2.0\,\% rms, most strongly near the minima, by more than
any error of state the authors allow. There either the measurements or IAPWS-95 is wrong, and the data alone cannot
determine which. Within about 0.05\,MPa of the critical point (1979) the speed depends on frequency, so those values are
not thermodynamic properties.

\paragraph{Method.}
The apparatus was a continuous-wave interferometer in which two z-cut lithium niobate transducers, 20\,mm across, faced each
other in a Kh18N10T autoclave (410--850\,K, 60\,MPa) in a nitrate-salt bath stable to $\pm0.01$\,K, with a gradient below
0.02\,K along the autoclave. One transducer was moved by a micrometer screw of 0.5\,mm pitch, and at fixed frequency
the speed follows from the spacing of the interference maxima on the recorder ($u = \lambda f$). The moving transducer
also stirred the sample before each reading, to remove the gravitational density gradient. Temperature was read on a
standard platinum resistance thermometer (PTS-10, $\pm0.01$\,K, IPTS-68) and pressure on an MP-600 piston gauge of
class 0.05, but neither paper says whether the pressures are gauge or absolute. Corrections for diffraction, the waveguide
effect (up to 0.03--0.04\,\%) and the expansion of the steel are applied. Away from the critical point the
interferometer agreed with a pulse-phase method within the experimental error. The stated instrumental error is
0.03--0.1\,\% (1980; 0.04--0.3\,\% near the critical point in 1979).

\paragraph{Corrections.}
In the 1980 table a pressure (22.20 for 20.20\,MPa, 377\degC) and a speed (456.8 for
466.8\,m\,s$^{-1}$, 426\degC) are corrected, and a repeated pressure and an outlying point are left as printed.

\paragraph{Evaluation: difficulties near the critical point.}
Five effects that grow as the critical point is approached
make these measurements difficult; the authors controlled two of them, two set the limits of the data, and one
they do not address.
\begin{itemize}
\item \emph{Dispersion.} Near the critical point sound is absorbed and its speed depends on frequency. At the critical
pressure the speed changes by 9.7\,\% between 0.48 and 3.55\,MHz (minimum 249.4\,m\,s$^{-1}$ at 22.124\,MPa, 647.38\,K);
the effect is absent above 22.227 and below 22.00\,MPa, and on the critical isochore more than 1.5\,K above $T_c$. The
1979 near-critical values are therefore category S. In 1980 dispersion appeared only at the minima of the 375 and
377\degC\ isotherms (1.8 and 0.4\,\% within 0.15\,MPa); those points were left out, and the 219 tabulated speeds, at
0.48\,MHz, are taken as thermodynamic.
\item \emph{Heating by the sound.} Absorbed sound heats the sample: a sustained 9\,V excitation raised the speed near the
critical point by up to 3.6\,m\,s$^{-1}$, an effect controlled by keeping the excitation at 0.1--0.3\,V.
\item \emph{Assignment of the state.} Near the minima the speed changes so steeply with temperature and pressure that
the errors of $T$ and $p$ dominate over that of the speed, and by the authors' estimate the total error is 1.1--1.9\,\% at
$(T-T_c)/T_c = 2\times10^{-5}$ and $(p-p_c)/p_c = 5\times10^{-5}$, against 0.03\,\% at $5\times10^{-3}$ and 0.1. Stirring
before each reading removes the density gradient that gravity sets up in the near-critical fluid.
\item \emph{Pressure basis.} Gauge pressure would add 0.1\,MPa, 5\,\% of the lowest pressures. Read as gauge, the three
isotherms nearest $T_c$ agree worse with IAPWS-95 (at 375\degC\ from 1.7 to 2.4\,\% rms), so the printed pressures are
more likely absolute.
\item \emph{Equilibration.} Near the critical point the fluid comes to thermal equilibrium slowly, and neither paper
states how long each state was held before reading. In the other near-critical work of the period it took hours: 1--2\,h
near $T_c$ in the VTI piezometer against 10--20\,min elsewhere\cite{Rivkin1966}, 10--12\,h per kelvin in the Dagestan
calorimeter\cite{Amirkhanov1969}, and 8--10\,h to steady state in the MEI enthalpy loop\cite{SheindlinSychev1963}.
Stirring removes the density gradient but does not establish thermal equilibrium, and a reading taken before equilibrium
would carry an error of state larger than the thermometry implies, which is the form of the misfit with IAPWS-95.
\end{itemize}

\paragraph{Evaluation: departures from IAPWS-95.}
At 450 and 500\degC\ the speeds lie above IAPWS-95 by 0.33 and
0.44\,\%, nearly uniformly in pressure, and one level per isotherm leaves 0.10--0.11\,\% rms, the stated instrumental error.
An error of state cannot produce such a uniform shift, since it would need temperatures 0.8 and 2.3\,K low, so the departure is a
level. Its simplest explanations are an error of the screw pitch, which scales every speed alike, or an error of IAPWS-95 at 720--775\,K. From 375
to 426\degC\ the measured minima are shallower or deeper than those of IAPWS-95 and lie at other pressures: on the
375\degC\ isotherm the departures reach $-6.5$ and $+4.6$\,\% on either side of the minimum, within 0.1\,MPa. One
temperature or pressure offset per isotherm halves the misfit (to 0.4--0.7\,\% rms) but needs $+0.06$ to $+1.6$\,K or
$-0.02$ to $-0.44$\,MPa. Even the smallest, on the two isotherms nearest $T_c$, is three to eight times the stated
temperature error. The misfit is therefore not an error of state within the authors' bounds. Because IAPWS-95 was fitted to no
sound speeds at these minima, either its shape there is wrong or the measurements carry an error that the method
does not name, such as incomplete equilibration; densities and heat capacities at the same states can decide between the two.

\paragraph{Recommended treatment.}
The 450 and 500\degC\ isotherms (category A) carry one level shared by the 1979 and
1980 papers for the screw pitch, prior $0\pm0.1$\,\% (the upper end of the stated instrumental error), and one pressure
offset for the 1980 paper, prior $0\pm0.1$\,MPa, for the unstated pressure basis (Table~\ref{tab:nuisances}). Their
departure from IAPWS-95, three to four times the prior of the level, is then a test of IAPWS-95 rather than an error to
be absorbed. The 375--426\degC\ isotherms are category C in an evaluation tied to IAPWS-95, but a new formulation should
be tested against them. If they are fitted, a temperature offset per isotherm within the stated $\pm0.02$\,K is the
allowance the method supports, and what remains should be reported rather than absorbed. The near-critical values of 1979
(category S) are not suitable for fitting. 

\paragraph{Compilations and comparisons.}
Sato \emph{et al.} omit one point, add a spurious row and store the 1979 critical
isotherm about 2.0\,K low. None of the Taganrog speeds entered the IAPWS-95 data set.

\subsection{Remaining groups}
\label{sec:othersmall}

Grigor'ev's near-critical isotherms are inconsistent with the other near-critical p-v-T data beyond the stated
uncertainty. Zheleznyi's densities are
normalized to 1.0000\,g\,cm$^{-3}$ at 4\degC\ and agree with IAPWS-95 to
$2.4\times10^{-4}$ down to $-23$\degC. Borzunov \emph{et al.} used a compression
chamber of 50KhFA, a chromium--vanadium spring steel close to AISI~6150, and a
manganin pressure gauge. The values attributed to Anisimov \emph{et al.} come from the
compilation of Holten \emph{et al.}\cite{Holten2014}, since the paper shows them only
in a figure. The single Podurets point (14.25\,Mbar) was re-reduced by Knudson
\emph{et al.}\cite{Knudson2012} to 1{,}392\,GPa and 3{,}592\,kg\,m$^{-3}$.

% ===========================================================================
\section{Issues common to the laboratories}
\label{sec:cross}

\subsection{Measured, reduced, smoothed and reprinted values}

Soviet papers of this period print the measured points, then the same points reduced
to round states, then smoothed tables, and often an integrated enthalpy, of which only the
first are observations. Table~\ref{tab:traps} lists the cases in which a compilation
took, or could easily take, the wrong column.

\begin{table}[!htbp]
\centering
\caption{Printed values that are not independent measurements.}
\label{tab:traps}
\small
\begin{tabular}{p{0.27\linewidth}p{0.3\linewidth}p{0.33\linewidth}}
\toprule
Kind & Where & Consequence if missed \\
\midrule
runs reduced with table derivatives, then averaged & MEI enthalpy 1962, 1963\cite{VukalovichZubarevPrusakov1962,Vukalovich1963} & the 1958 table derivatives enter the data \\
values read from smoothed curves & Sheindlin \& Gorbunova, Table 5\cite{SheindlinGorbunova1964} & smoothed values treated as data \\
compiled table filed as measurement & Sirota 1963\cite{Sirota1963b} & 88 computed values treated as data \\
reprint presented as new data & Sirota \emph{et al.} 1966\cite{Sirota1966}; Sirota \& Grishkov 1968\cite{SirotaGrishkov1968} (preliminary release of the 1970 points); Mamedov 1979\cite{Mamedov1979} & double counting, inside the IAPWS-95 data set \\
step mean and ``true'' value of one run & Sirota \& Mal'tsev 1962a, b\cite{SirotaMaltsev1962a,SirotaMaltsev1962b} & one measurement counted twice \\
relative measurement tied to a table or equation & Ural papers; Zheleznyi\cite{Zheleznyi1969} & level information that is not independent \\
derived quantities & virial coefficients\cite{Vukalovich1967}; saturation \cv\cite{Amirkhanov1969} & --- \\
\bottomrule
\end{tabular}
\end{table}

Every Soviet calorimeter also depends on water properties taken from elsewhere, and none of them is recorded
in the compilations. The
VTI flowmeter uses the atmospheric \cp\ of Osborne \emph{et al.}\ with Koch's pressure term in
1956--1958, then a computed water \cp\ near 30\degC: from Sirota and Belyakova for 1959 (and, not
restated, for 1960--1962), printed in the paper for 1963, unstated for 1966, and from Kell and Whalley
for 1970. The MEI cold calorimeter uses Koch's \cp,\cite{Koch1934} and the MEI enthalpies add an unnamed
condensate enthalpy and use the cooling-water \cp\ of Kirillin and Sheindlin's textbook (1958) or of
Stimson (1962).

\subsection{Corrections published by the authors}

Table~\ref{tab:errata} collects the corrections that the authors published, mostly in
footnotes to later papers.

\begin{table}[!htbp]
\centering
\caption{Author corrections and their consequence for evaluation.}
\label{tab:errata}
\small
\begin{tabular}{p{0.32\linewidth}p{0.2\linewidth}p{0.18\linewidth}p{0.2\linewidth}}
\toprule
Correction & Published in & Applies to & Consequence \\
\midrule
one point declared erroneous & Sirota 1958\cite{Sirota1958} & Sirota \& Timrot 1956 & W \\
re-reduction with computed flowmeter \cp, 0.1--0.3\,\% lower & Sirota \emph{et al.} 1966\cite{Sirota1966} & VTI 1956, 1958 & corrected values for 6 of 90 points; the rest per isobar, $-0.06$ to $-0.37$\,\% \\
isobar labels and assigned temperatures & Sirota \& Mal'tsev 1962b\cite{SirotaMaltsev1962b} & 1962a & temperatures: prior of a shared offset; pressures: not applied (Sec.~\ref{sec:vti-cp}) \\
new heat-loss coefficient, $+1.7$--10.5\,kJ\,kg$^{-1}$ & Vukalovich \emph{et al.} 1962\cite{VukalovichZubarevPrusakov1962} & MEI 1958 enthalpies & W \\
``corrected'' critical isotherm & Rivkin \& Akhundov 1963\cite{RivkinAkhundov1963} & their 374.15\degC\ isotherm & use the measured points \\
recalculation: pressures to 51\,MPa lowered, mostly by 0.072\,\%; five 360\degC\ volumes raised up to 0.04\,\%; handwritten 380.077\degC\ corrections restore the 1974 values & Aleksandrov \emph{et al.} 1976b\cite{Alexandrov1976b} & Aleksandrov \& Larkin 1974\cite{AlexandrovLarkin1974} & apply; 1974 values W \\
earlier \cv\ up to 4\,\% high & Kerimov 1968\cite{Kerimov1968} & 1962, 1963 data & C \\
results of the two St3 vessels rejected & Amirkhanov \emph{et al.} 1969\cite{Amirkhanov1969} & early vessels & W \\
\bottomrule
\end{tabular}
\end{table}

\subsection{Recommended corrections, nuisances and priors}
\label{sec:nuisances}

For the data judged suitable for reference-level evaluation (category A), three kinds of
allowance are needed beyond the point-to-point scatter of the data (the stated uncertainties are in Tables~\ref{tab:vti-cp}--\ref{tab:other}):
\begin{itemize}
\item A \emph{fixed correction} is applied to the printed values before any fit: a misprint, a
re-reduction published by the authors, or a change of an auxiliary property (the flowmeter
water \cp), and it carries no free parameter. The conversion of temperatures to ITS-90 is a
fixed correction for every data set: the assigned temperature is shifted, the two ends of
each calorimeter step are converted, and other heat capacities and per-kelvin quantities
take the factor of Sec.~\ref{sec:compilations}. Because it is common to all, it is not listed in
Table~\ref{tab:nuisances}.
\item A \emph{nuisance} is a parameter estimated together with an equation of state, for an
error that is known to exist but whose size is not known for each point, and it is shared by all
points of a data set or of a defined group (an isobar, a paper). The forms used here are a
\emph{level} $b$, $y = y_{\mathrm{pub}}(1+b)$; a \emph{level linear in temperature},
$y = y_{\mathrm{pub}}[1 + b_0 + b_1(T-T_0)/\Delta T]$, or in pressure, with $(p-p_0)/\Delta p$
in place of $(T-T_0)/\Delta T$, where $T_0$ and $p_0$ are a reference state and $\Delta T$ and $\Delta p$
fixed intervals that make $b_1$ the change of the level per interval; a \emph{temperature offset} $\beta$, with
the point evaluated at $T_{\mathrm{pub}}+\beta$; a \emph{pressure offset} $\delta p$, at
$p_{\mathrm{pub}}+\delta p$; and an \emph{enthalpy offset},
$h = h_{\mathrm{pub}} + h_0$.
\item A \emph{prior} is a Gaussian on a nuisance, centre $\pm$ standard deviation. Its width is
the authors' stated systematic error where they give one, and its centre is zero, because a value stated by
the authors or by a later evaluation is applied as a fixed correction and the nuisance measures
any remaining departure from the corrected values.
\end{itemize}
Nuisances are assigned from the error budget of each method rather than from agreement with IAPWS-95, so
that they remain valid for another equation of state. The uncertainty of the state, the stated
uncertainties of $T$ and $p$ carried through the derivatives of the property, belongs to the point
uncertainty and not to a nuisance, since it rises steeply near the critical point and is negligible
elsewhere; this holds for every type of piezometer. Where the papers state their volume
calibration, it lies within the stated error (0.01--0.035\,\% for the VTI piezometers against
0.04--0.05\,\%; $\pm0.01$\,\% for Zubarev \emph{et al.}\ 1977b against 0.2\,\%), so no separate
volume level is recommended, except for Rivkin \emph{et al.}\ 1964, whose volume term (0.03--0.035\,\%)
is nearly all of its stated 0.04\,\% and is carried as a level. A temperature offset is added only where a shared calibration or
scale is in doubt. Table~\ref{tab:nuisances} lists the recommendations.

\subsection{The compilations}
\label{sec:compilations}

Across the Soviet data sets there are 3{,}872 differences between the print and a
compiler's copy, counting only differences larger than the rounding of the copy: 3{,}041 in Sato \emph{et al.}, 808 in Wagner and Pru{\ss} and 23 in
Holten \emph{et al.} Most of them are numerical rather than substantive, and they comprise:
\begin{itemize}
\item conversions of the stated temperatures (1{,}283), including IPTS-48 values
converted as if IPTS-68 (89), the reverse (219) and double conversions (34);
\item the temperature-scale correction of heat capacities applied by Sato
\emph{et al.} (1{,}551; discussed at the end of this subsection);
\item points listed in more than one file (339);
\item unit confusions: kgf\,cm$^{-2}$ taken as bar (31), 15\,\textdegree C or
thermochemical versus IT calories (25 and 2) and ml versus cm$^3$ (27);
\item other conversion artifacts in the copies (130);
\item copies taken from the paper's other printed pressure column (25);
\item transcription errors (43) and wrong state assignments (66);
\item copies that carry a published or corrected value (304): the authors' ``true''
\cp\ in place of the measured step mean (46: the same 23 values of 1962a in each compilation;
eight further true values of 1962b agree with their reprint in Sirota \emph{et al.} 1966 and
so are not counted here), or a correction published by the authors
or established here (258);
\item copies of an earlier publication of the same points, Sirota and Grishkov's 1968
conference report\cite{SirotaGrishkov1968} (13), and of a value the authors printed twice, once reduced to
another isotherm (4);
\item 29 differences without an identified mechanism, none of which puts the print in doubt: for
nine, another compilation agrees with the print; thirteen are in data not considered
for reference use, eleven of them Sato's copy of the withdrawn 1958 MEI enthalpies;
four are temperatures about 1\,K off in copies of two Sirota and Mal'tsev 1962a points,
two of them taken by both compilations from the authors' 1966 reprint; two are
pressures in Sato's copy of Rivkin \emph{et al.} 1964, where the paper's two pressure
columns agree with each other; and one is a Borzunov 1974 density that differs by less
than its uncertainty.
\end{itemize}
Many of these are artifacts of matching: where an author printed repeated runs at the same
state, a copy paired in printed order can be compared with the wrong run, giving an apparent
difference of a few tenths of a per cent.
The substantive cases are those noted above: Mamedov's reprint treated as data, the
reprints in ``Sirota \emph{et al.} 1966'', Sirota and Grishkov's points at the wrong
isobar, Erokhin and Kal'yanov's critical isotherm, Sheindlin and Gorbunova's pressures, and the omitted plateau and near-critical points.

\paragraph{The temperature-scale correction of heat capacities.}
A heat capacity is a quantity of heat divided by a temperature step, and a step of one
kelvin on IPTS-48 or IPTS-68 is not exactly one kelvin on ITS-90. Converting such data
therefore requires, besides the shift in the assigned temperature, a factor
\begin{equation}
X_{90} = X_{\mathrm{old}}\left[1 - \frac{\mathrm{d}(T_{90} - T_{\mathrm{old}})}{\mathrm{d}T_{90}}\right],
\end{equation}
which for IPTS-68 differs from unity by less than 0.04\,\% between about 60 and
900\,K\cite{Harvey2026}. Where the end temperatures of each step are printed, as for
the VTI data, converting them and recomputing is preferable to applying the
factor\cite{Harvey2026}.

Sato \emph{et al.} legitimately applied the factor to the heat capacities and other per-kelvin
quantities in their files, whereas Wagner and Pru{\ss} generally did not, the exceptions being Sirota \emph{et al.} 1966, Sirota and Grishkov 1968,
and the two saturation tables of Sirota 1963, where corrections equal to Sato's were used.
As a consequence, the same measurement appears in the two compilations with
values differing by up to about $4\times10^{-4}$ below 630\degC. Sato's factor follows
the IPTS-68 derivative even for data on IPTS-48, such as the VTI heat capacities; for
1{,}551 values his copy equals the print times that factor to within about
$3\times10^{-5}$, the level of rounding in the copies. The one case in which the size
matters is Amirkhanov's \cv\ at 630--760\degC, where Sato's values lie about
0.5\,\% below the print, the range in which IPTS-48 was realized with the
Pt--PtRh thermocouple.

\subsection{Instruments and their accuracy}
\label{sec:instruments}

The papers identify instruments used and often give an accuracy class for them
(Table~\ref{tab:instruments}). In Soviet usage the class of an instrument is the limit
of its permissible basic error, in per cent. For dead-weight piston gauges it is a
percentage of the measured pressure, as Vukalovich \emph{et al.} state for their
Zhokhovsky gauges (0.05\,\% of the measured pressure)\cite{Vukalovich1958}. For DC
potentiometers it is a percentage of the reading, with an additional small term set by
the range in use, so that the stated figure applies near the top of a
range\cite{GOST9245}. For spring gauges it is a percentage of the upper limit of the
scale. The ``first-class'' of the standard thermometers in several papers denotes a rank in
 the chain of verification below the state standard
(in Russian, \emph{obraztsovyi 1-go razryada}) and does not define an accuracy class.

Translated into the measured quantities, these classes are small. For example, a potentiometer of
class 0.002 reads the voltage across a platinum resistance thermometer to
$2\times10^{-5}$, equivalent to about 0.005\,K near 0\degC\ and about 0.01\,K near
300\degC. On a Pt--PtRh10 thermocouple at 600\degC\ (about 5\,mV, 10\,\textmu
V\,K$^{-1}$) its proportional term is about 0.1\,\textmu V, or 0.01\,K. The voltage
measurement therefore limited none of the temperatures reviewed here, whose limits lay instead in
the calibration of the thermometers, in the realization of IPTS-48 above 630\degC, where
the MEI estimated about 0.2\degC, and in the uniformity and stability of the
thermostats. Likewise a piston gauge of class 0.01--0.05 contributes less than
$10^{-4}$ to the density of the compressed liquid, whose relative change with pressure
is small, and a power measurement of 0.05--0.1\,\% is one modest term in a calorimetric
error budget dominated by flow rate, heat losses and the temperature rise. The quartz
references of the frequency counters are many orders of magnitude better than the
sound speeds measured with them, which are limited by the acoustic path length,
diffraction, temperature and the definition of the interval being timed. The counter starts on
the transmitted pulse and stops on an echo whose shape and amplitude are not fixed. The operator sets the level at which it stops, and any change of the echo with state, through
attenuation, dispersion or the acoustic coupling at the transducers, changes the measured time
of flight.

The stated uncertainties of the data exceed the instrument classes by one to two orders of
magnitude, except in three situations where instrument accuracy matters. First, near the bottom of a range a
class referred to the range is a large fraction of the reading: Sirota and Timrot's
spring gauge of class 0.35 on a 50\,\kgf\ scale allows $\pm0.18$\,\kgf, or 0.9\,\%, at
20\,\kgf\cite{SirotaTimrot1956}. Second, near the critical point a pressure error of
0.01\,\% (2\,kPa at 22\,MPa) corresponds to a large error in density, which is why
near-critical comparisons in this review are made in pressure at the printed temperature
and density. Third, in calorimetry close to the critical point the temperature step
becomes small (0.08\degC\ in the Dagestan work), and the error of the step,
including the range term of the potentiometer and parasitic e.m.f., becomes a significant
fraction of it. Where data depart from IAPWS-95 by more than their stated uncertainty, as do
the MEI flow-calorimeter \cp\ and the Dagestan \cv, the cause is to be sought in the
method rather than in the instruments.

\subsection{Measurements near the critical point}
\label{sec:nearcrit}

Near the critical point the limit on a measurement is set by the fluid
itself rather than by its instruments,\cite{Moldover1979} through two effects that grow as the critical point is approached
and that no stated uncertainty of the period includes: gravity, and the time the fluid takes to reach equilibrium.

The weight of the fluid makes the pressure at the bottom of a cell higher than
at the top, by about 230\,Pa in the 72\,mm VTI sphere. Far from $T_c$ this is negligible, but the
compressibility diverges at the critical point, and the same pressure difference then produces a
density difference. On the critical isochore, in cells 6--10\,cm high, it reaches 0.04\,\%, about the
stated error of the VTI piezometers, at 3--4\,K above $T_c$, and 0.2\,\% within about
1\,K\cite{Huber2009}. A piezometer then holds fluid of a range of densities, and an isochoric
calorimeter measures \cv\ averaged over that range, which rounds its maximum. The pressure is
hardly affected: compared in pressure, as in this review, the effect is a few parts per million. Within a
few tenths of a kelvin, however, the density no longer varies linearly with height, the mean density
in the cell no longer belongs to a single state, and the spread becomes an uncertainty of the state
even in pressure.

Equilibrium is slow to establish because heat spreads by diffusion, and the thermal
diffusivity of water\cite{Huber2012} falls by a factor of about 40 between 65\,K and 0.65\,K above
$T_c$. By conduction alone the 72\,mm sphere would settle in about half an hour 65\,K above $T_c$, but
would take about a day at 0.65\,K. The difficulty lies in the density: near $T_c$ the temperature evens out
within seconds through the adiabatic piston effect,\cite{OnukiFerrell1990,Boukari1990} but the density
distribution follows only by diffusion, so a thermometer can show a steady reading long before the
state has settled. The VTI piezometers were read 10--20\,min after a change away from $T_c$ and over
1--2\,h near it,\cite{Rivkin1966} and the Dagestan calorimeter was heated through 1\,K in 10--12\,h near
$T_c$\cite{Amirkhanov1969}. These times lengthen about as fast as the diffusivity requires down to a few
kelvin from $T_c$, but not within about 1\,K. Rivkin \emph{et al.} observed this shortfall:
following the pressure for 8--10\,h, they found that it changed by a further 0.02--0.03\,\kgf\ after
the first 2\,h\cite{Rivkin1966}. Within about 1\,K of $T_c$ these data therefore carry an error of state
larger than their stated uncertainties.

Flow calorimeters are affected less. The fluid passes through the calorimeter continuously, so no
closed volume has to settle; only the temperature across the tube has to even out between the heater
and the outlet thermometer, which takes about 10--60\,s for a tube of 1\,mm radius at the maximum of
\cp\ and 5--10\,s a few kelvin away. Their limit near the critical point is the stability of the state.
Just above the critical pressure \cp\ has a sharp maximum on each isobar, and the line through these
maxima runs from the critical point into the supercritical region. Near that line a pressure error of
0.01\,\% changes \cp\ by 0.3--1\,\%, and a temperature error of 10\,mK changes it by up to 0.8\,\%
(IAPWS-95 on the 22.5--24.5\,MPa isobars). The VTI group steadied the pressure with a nitrogen buffer
for its near-critical runs and published a temperature correction for the near-critical
isobars\cite{SirotaMaltsev1962b}.

\subsection{Units and scales}

Most papers use kgf\,cm$^{-2}$. Gauge or absolute pressure is stated only in the VTI
1960 and 1962a papers, the MEI \cp\ papers of 1954--1958, Kirillin and Zubarev, and Kirillin and Ulybin (ata); elsewhere absolute
pressure is inferred, conclusively for Sirota and Timrot (from saturation) and for
Sheindlin and Gorbunova (from $t_s = 364.08$\degC\ at 200\,\kgf). The IT kilocalorie is
assumed for VTI and MEI. Vukalovich \emph{et al.} 1958 print an unexpanded
abbreviation, and the 1962 and 1963 papers state international kilocalories. Before 1968 the
temperature scale is IPTS-48, realized with Pt resistance thermometers calibrated at
VNIIM, VNIIKSMIP or VNIIK. Sirota and Timrot\cite{SirotaTimrot1956}, Vukalovich \emph{et al.} 1958\cite{Vukalovich1958}
and the 1962 density paper\cite{Vukalovich1962} cite the international scale, but most papers do not state it. The 1976 Aleksandrov report
states IPTS-68, and the 1972 heavy-water paper is taken on it by date.

% ===========================================================================
% ===========================================================================
\section{Conclusions}
\label{sec:concl}

The Soviet record on water between 1953 and 1984 is large and uneven. Sirota's flow-calorimeter \cp, Rivkin's near-critical densities, the MEI
piezometer densities from 1959 on and the steam enthalpies, and Aleksandrov's sound speeds and
low-temperature densities are its best parts and remain suitable for reference-level evaluations. The MEI
flow-calorimeter \cp, Kirillin's piezometer volumes of 1953 and 1958 and those of 1955 below 420\degC\ (the 1955 isotherms above 420\degC\ and his 1959
re-measurements are reliable), and the Dagestan
\cv\ are not consistent with the rest of the thermodynamic surface and should be used for
comparison only. The printed Russian
texts, read in full, add information the compilations lost: which numbers are
measurements, which auxiliary water properties enter the reductions, and which
corrections the authors published. Restoring that information changes the
standing of several hundred points and shows that at least one data set entered the
IAPWS-95 data set as independent when it is not. Where the papers document a flaw, it also
allows the printed values to be corrected by the authors' methods, namely re-reductions and
errata the compilations did not carry, modern auxiliary water properties in the calorimeter
reductions, and conversion to ITS-90. With these corrections applied, and nuisance parameters
for the errors that are known only in bound, the corrected values are a better statement of
the measurements than the printed tables. The same procedure, which meets the requirements of the VIM for reference data and of the GUM for documenting
a measurement, is the basis for adding other data to the database by critical review.\section*{Data availability}
The data reviewed here are available in the repository \texttt{soviet-water-data} (\url{https://github.com/jmichaelb/soviet-water-data};
DOI to be assigned on publication). For every value it gives the citation, the locator in the source
(table, row and column), the conversion applied and the assessment category (Table~\ref{tab:categories}); for each data set,
the method record and stated uncertainties; the corrections with their evidence, the misprint register, and the
recommended nuisances and priors of Table~\ref{tab:nuisances}; the compilers' copies and how each differs from the print;
and the scripts that recompute the counts of Table~\ref{tab:status} and every comparison with IAPWS-95 quoted here.
Source documents and verbatim transcriptions are not distributed for copyright reasons.

\section*{Acknowledgments}
The author thanks Allan Harvey for assistance in providing older literature.
The exhaustive efforts of the University of Washington Interlibrary Loan Department
personnel in tracking down sources important for this study are acknowledged and appreciated. 
Continued support and discussions with Baptiste Journaux were important in completing this work.
Work was supported by NASA's Astrobiology Institute Icy Worlds (13-13NAI7 2-0024) and Hydrocarbon Worlds
(17-NAI8-0017) projects, by NASA's Solar System Working program (80NSSC17K0775,23-2345
SSW23-0080, NNX13AL23G).

\section*{Author declarations}
No AI tool is an author of this work. The author is accountable for the accuracy and
integrity of all data, transcriptions, analyses and conclusions, including any errors
introduced by AI-assisted tools. The author has no conflicts to disclose.

% ===========================================================================
% long tables of Sec. 11, set after the main text
\clearpage
\begin{table}[!htbp]
\centering
\caption{Recommended fixed corrections, nuisances and priors for the Soviet data of category A.
Forms as defined in Sec.~\ref{sec:nuisances}. Nuisances are assigned from the error budget of each method, not from agreement with IAPWS-95. Data sets not listed have no identified shared systematic term; their stated uncertainties, and the uncertainty of the state, are carried in the point uncertainty.}
\label{tab:nuisances}
\small
\begin{tabular}{p{0.2\linewidth}p{0.32\linewidth}p{0.24\linewidth}p{0.15\linewidth}}
\toprule
Data set & Fixed correction & Nuisance & Prior \\
\midrule
Sirota \& Timrot 1956 & authors' 1966 re-reduction (flowmeter water \cp): 6 printed values; the other 55 points per isobar for a flowmeter at 20\degC, $-0.06$ to $-0.27$\,\%; then flowmeter water \cp\ to IAPWS-95, $+0.018$ to $+0.040$\,\% (net $-0.04$ to $-0.23$\,\%); one point withdrawn & (i) level shared with the 29 points of 1958 (flowmeter temperature); (ii) level per isobar, all six isobars (calorimeter systematic error) & (i) $0\pm0.07$\,\% about the per-isobar values; (ii) $0\pm1.5$\,\%, the authors' 0.7--1.5\,\% \\
Sirota 1958 & authors' 1966 re-reduction per isobar, $-0.06$ to $-0.37$\,\%; then flowmeter water \cp\ to IAPWS-95, $+0.018$ to $+0.045$\,\% (net $-0.04$ to $-0.33$\,\%) & (i) level shared with 1956, as above; (ii) level on the paper (rebuilt calorimeter) & (i) as above; (ii) $0\pm0.75$\,\%, the authors' error above 400\degC \\
Sirota \& Mal'tsev 1959, 1960 & flowmeter water \cp\ to IAPWS-95 ($+0.004$ to $+0.145$\,\%); misprints & level shared by the two papers (1959 apparatus) & $0\pm0.4$\,\%, the authors' 0.2--0.4\,\% (1960: $\le0.6$\,\%) \\
Sirota \& Mal'tsev 1962a, 1962b & flowmeter as above; misprints; pressures as printed & level shared by the two papers (1961 apparatus) & $0\pm0.4$\,\% \\
\quad four near-critical isobars & temperatures $-0.05$\,K on 22.6, 23.5 and 27.0\,MPa (authors' erratum); 24.5\,MPa as printed & temperature offset, shared & $0\pm0.05$\,K \\
Sirota \emph{et al.} 1963 & misprints & level & $0\pm0.5$\,\% \\
Sirota \& Grishkov 1966 & none (the 1{,}000\,\kgf\ (98.1\,MPa) heading is missing from the table and is read from the text) & level per isobar (five) & $0\pm0.5$\,\%, the authors' $\le0.5$\,\% \\
\bottomrule
\end{tabular}
\end{table}

\begin{table}[!htbp]
\centering
\caption{Continuation of Table~\ref{tab:nuisances}.}
\label{tab:nuisances-2}
\small
\begin{tabular}{p{0.2\linewidth}p{0.32\linewidth}p{0.24\linewidth}p{0.15\linewidth}}
\toprule
Data set & Fixed correction & Nuisance & Prior \\
\midrule
Sirota \emph{et al.} 1970 & pressure labels interchanged & level linear in $T$, $T_0 = 30$\degC, $\Delta T = 10$\,K & $b_0$, $b_1$: $0\pm0.3$\,\% \\
Vukalovich \emph{et al.} 1962, 1963 (enthalpy runs) & none; 1958 values withdrawn & per paper: enthalpy offset within the stated maximum error (loss elimination; condensate reference); level on $i - i_k$ (cooling-water heat) & $h_0$: $0\pm6.3$\,kJ\,kg$^{-1}$; level: $0\pm0.1$\,\% \\
Sheindlin \emph{et al.} 1963, Sheindlin \& Gorbunova 1964 & misprint (run 13); run 12 withdrawn & shared by both papers: enthalpy offset (inlet-water enthalpy, Vukalovich's tables); level on $i - i_{\mathrm{in}}$ (flowmeter and heater calibration) & $h_0$: $0\pm1$\,kJ\,kg$^{-1}$; level: $0\pm0.3$\,\% \\
Zubarev \emph{et al.} 1977b & translation misprint (12.814 $\to$ 12.844) & none identified (volume check $\pm0.01$\,\%; state uncertainty in the point uncertainty) & --- \\
Rivkin \emph{et al.} 1964 & none (pressures from the kgf\,cm$^{-2}$ column) & level on $v$ (piezometer volume at 380\degC, including the deformation correction); the random part is below 0.005\,\% & $0\pm0.035$\,\% \\
\bottomrule
\end{tabular}
\end{table}

\begin{table}[!htbp]
\centering
\caption{Continuation of Table~\ref{tab:nuisances}.}
\label{tab:nuisances-3}
\small
\begin{tabular}{p{0.2\linewidth}p{0.32\linewidth}p{0.24\linewidth}p{0.15\linewidth}}
\toprule
Data set & Fixed correction & Nuisance & Prior \\
\midrule
Aleksandrov \& Larkin 1976; Aleksandrov \& Kochetkov 1979, 1980 & misprints & level per separating tube: quartz (1976, to 250\degC); steel (1976 above 250\degC, 1979, 1980); level linear in $p$, shared; level linear in $T$ (1976 steel tube) & levels $0\pm0.02$\,\%; $p$: $0\pm0.015$\,\% at 70\,MPa; $T$: $0\pm0.015$\,\% at 374\degC \\
Chukanov \& Skripov 1971, Evstefeev \emph{et al.} 1977 & none & anchored level per isotherm: value at the saturation pressure set to the surface's $\rho'(T)$ (replaces the 1969 table value); shape only & none (anchored) \\
Evstefeev 1978, Evstefeev \emph{et al.} 1979 & none & anchored level per isotherm, matched to the surface at the anchor states (1978: stable-region points; replaces the 1977 equation); shape only & none (anchored) \\
Erokhin \& Kal'yanov 1979, 1980 & misprints (1980) & level shared by the two papers (interferometer length scale); 1980: pressure offset (gauge or absolute not stated) & level $0\pm0.1$\,\%; offset $0\pm0.1$\,MPa \\
\bottomrule
\end{tabular}
\end{table}

\begin{table}[!htbp]
\centering
\caption{Instruments named in the papers, with their stated accuracy class or error, and the
stated uncertainties of the state and of the result (mostly maximum errors). Class figures in per cent.}
\label{tab:instruments}
\footnotesize\setlength{\tabcolsep}{4pt}
\begin{tabular}{p{0.12\linewidth}p{0.40\linewidth}p{0.23\linewidth}p{0.19\linewidth}}
\toprule
Laboratory & Instruments (stated class or error) & State & Result \\
\midrule
VTI, \cp & Zhokhovsky piston gauge Zh-1000, 0.05; at 1.96\,MPa a spring gauge of class 0.35 with a 4.9\,MPa scale (1956); MP-2500 (1970); PPTN-1 potentiometer (1956--1963); R308, class 0.001 as printed, and R306 (1970); Pt resistance thermometer, PtRh--Pt and Cu--copel thermocouples\cite{SirotaTimrot1956,SirotaMaltsev1959,SirotaGrishkov1966,Sirota1970} & inlet $t$ 0.05\degC\ (1959), thermocouple calibration $\le 0.01$\degC\ to 500\degC, 0.03\degC\ above (1966); $\Delta t$ 0.001--0.002\degC; $p$ 0.05--0.1\,\% & \cp\ 0.2--0.6\,\% systematic (1959--1970); 0.7--1.5\,\% (1956); 0.75--1.5\,\% (1958); heater power $\le 0.05$\,\% \\
VTI, p-v-T & MP-2500 piston gauge, 0.01; standard Pt resistance thermometers (VNIIM); P-308 potentiometer, 0.002, from 1965\cite{RivkinAkhundov1962,Rivkin1964,Rivkin1966} & $t$ $\pm$0.01--0.02\degC; $p$ 0.01\,\% & $v$ 0.04--0.05\,\% maximum (0.10\,\% at the lowest pressures, 1963) \\
MEI, \cp & Pt resistance thermometers; Diesselhorst five-decade potentiometer (1954), PMS-48 (1957); two standard spring gauges, maximum error 1\,\kgf\ (1954); Zhokhovsky piston gauge (1957)\cite{Sheindlin1954,RasskazovSheindlin1957} & $p$ 1\,\kgf\ (1954); $t$ not stated & \cp\ 1.5--2\,\% maximum \\
MEI, $H$ & Zhokhovsky piston gauge, 0.05 of reading; Pt resistance thermometers (VNII KSMIP); above 650\degC\ a Pt--PtRh10 thermocouple on a PMS-48 potentiometer (1963)\cite{Vukalovich1958,Vukalovich1963,SheindlinSychev1963} & $t$ ``a few hundredths of a degree'' (1958); $p$ 0.05\,\%; state assignment $\le 1.7$\,kJ\,kg$^{-1}$ (1963) & $h$ 6.3\,kJ\,kg$^{-1}$ maximum (1958--1963); 9.2\,kJ\,kg$^{-1}$ (Sheindlin \emph{et al.} 1963) \\
MEI, $\rho$ & Zhokhovsky piston gauges, 0.05, with differential manometers; MP-50 below 4.9\,MPa; MP gauges, 0.05 (1977); standard Pt resistance thermometers on a PMS-48 potentiometer; Pt--PtRh10 thermocouples above 630\degC\cite{KirillinUlybin1958,Vukalovich1961,Vukalovich1962,Zubarev1977a} & $t$ gradients $\le 0.04$\degC\ (1959), about 0.2\degC\ above 630\degC\ (1962), 0.03--0.04\,K (1977); $p$ 0.05\,\% & $v$ 0.2\,\% (1953, 1959c, 1961, 1962), 0.1--0.2\,\% (1955, 1977), 0.25\,\% (1959a), 0.06--0.08\,\% (1959) \\
\bottomrule
\end{tabular}
\end{table}

\begin{table}[!htbp]
\centering
\caption{Continuation of Table~\ref{tab:instruments}.}
\label{tab:instruments-2}
\footnotesize\setlength{\tabcolsep}{4pt}
\begin{tabular}{p{0.12\linewidth}p{0.40\linewidth}p{0.23\linewidth}p{0.19\linewidth}}
\toprule
Laboratory & Instruments (stated class or error) & State & Result \\
\midrule
MEI, Aleksandrov & MP-60, 0.02 (1976a); MP-6 and MP-60, 0.02, and MP-600, 0.05 (sound speeds, 1976); dead-weight gauge, 0.05 (1980); Pt resistance thermometers on R-348 potentiometers, $t$ held to $\pm0.003$\degC\ (1976); Ch3-33 and Ch3-35A counters with a 10\,MHz quartz reference\cite{Alexandrov1976a,AlexandrovLarkin1976,AlexandrovKochetov1979a,AlexandrovKochetov1980} & $t$ 0.03--0.04\degC\ (1980); $p$ 0.02--0.05\,\% & $v$ 0.03\,\% maximum (1972)\cite{Tsederberg1972}; $w$ 0.008--0.02\,\% (1976), 0.02--0.03\,\% rms (1979, 1980), both without the state \\
Dagestan, \cv & R308 potentiometer, class 0.002, with Cu--constantan and (above 450\degC) Pt--PtRh thermocouples; Pt resistance thermometer (VNIIFTRI, calibrated at VNIIK); heater power to 0.1\,\%\cite{Amirkhanov1969} & $t$ not stated; $p$ not measured (isochores from mass and volume) & \cv\ 2--3\,\% (1962); 1.5--2\,\% to 500\degC, 3\,\% at 800\degC\ (1969); vapour 2\,\% (1975) \\
Ural, $\rho$ and $w$ & mercury thermometer (1971); Cu--constantan thermocouple calibrated against a standard Pt resistance thermometer (1978--1979); three standard spring gauges (1971); MP-60, 0.02, and MP-600, 0.05 (1978--1979); KM-6 cathetometer (meniscus); Ch3-34A counter (pulse delay)\cite{ChukanovSkripov1971,Evstefeev1979} & $t$ $\pm$0.1\degC; $p$ not stated (1971), 0.02--0.05\,\% (1978--1979) & $\rho$ $\le 0.07$\,\% (1971), 0.05\,\% relative (1977); $w$ about 0.2\,\% (1979) \\
Grozny, $\rho$ & MP-2500 and MP-600, 0.05; MP-60, 0.02; KR-5 mercury barometer, 0.01; first-class standard TSP-10 thermometers on a P348 potentiometer, 0.002\cite{Grigoryev1974} & $t$ thermometers agree to 0.004\degC, thermostat $\pm$0.003\degC; $p$ 0.02--0.05\,\% & $v$ 0.018--0.043\,\% limiting, up to 0.11\,\% at $v = 0.1$\,m$^3$\,kg$^{-1}$ \\
Taganrog, $w$ & MP-600, 0.05, with a mercury null separator; standard PTS-10 thermometer\cite{ErokhinKalyanov1979,ErokhinKalyanov1980} & $t$ $\pm$0.01\,K, gradient $<0.02$\,K; $p$ 0.05\,\% & $w$ 0.03--0.1\,\% (instrumental); with the state, up to 1.9\,\% near the critical point \\
\bottomrule
\end{tabular}
\end{table}

% ===========================================================================
\clearpage
\appendix
\section{Assessment of every Soviet data set}
\label{app:status}

\begin{table}[!htbp]
\caption{Soviet data sets reviewed here: VTI and MEI. Assessment categories as in Table~\ref{tab:categories}; counts are numbers of values.}\label{tab:status}
\footnotesize
\begin{tabular}{p{0.105\linewidth}p{0.445\linewidth}p{0.145\linewidth}rp{0.14\linewidth}}
\toprule
Laboratory & Data set & Range ($T$; $P$) & Values & Assessment \\
\midrule
% generated by h2o_db/_local/tools/review/review_assessments.py from review_assessments.csv; do not edit
% part 1 (split_status_rows.py)
VTI & \dataset{SirotaTimrot1956:cp} & 487--654 K; 1.96--11.8 MPa & 62 & A 61, W 1 \\
VTI & \dataset{Sirota1958:cp} & 587--827 K; 1.96--14.7 MPa & 29 & A 29 \\
VTI & \dataset{SirotaMaltsev1959:cp} & 285--774 K; 2.55--49 MPa & 230 & A 230 \\
VTI & \dataset{SirotaMaltsev1960:cp} & 736--872 K; 29.4--49 MPa & 26 & A 26 \\
VTI & \dataset{SirotaMaltsev1962a:cp} & 578--775 K; 12.3--27 MPa & 252 & A 249, S 3 \\
VTI & \dataset{SirotaMaltsev1962a:cp_true} & 636--668 K; 19.6--27 MPa & 127 & D 127 \\
VTI & \dataset{SirotaMaltsev1962b:cp} & 620--869 K; 5.88--22.1 MPa & 44 & A 44 \\
VTI & \dataset{SirotaMaltsev1962b:cp_true} & 638--658 K; 19.6--22.1 MPa & 17 & D 17 \\
VTI & \dataset{Sirota1963:cp} & 613--875 K; 58.8--78.5 MPa & 58 & A 58 \\
VTI & \dataset{Sirota1963b:cp_sat_l} & 273--645 K & 44 & D 44 \\
VTI & \dataset{Sirota1963b:cp_sat_v} & 273--645 K & 44 & D 44 \\
VTI & \dataset{Sirota1966:cp} & 638--669 K; 19.6--22.1 MPa & 14 & D 14 \\
VTI & \dataset{SirotaGrishkov1966:cp} & 453--968 K; 39.2--98.1 MPa & 60 & A 60 \\
VTI & \dataset{Sirota1970:cp} & 272--306 K; 19.6--98.1 MPa & 52 & A 52 \\
VTI & \dataset{RivkinAkhundov1962:psat} & 623--647 K & 7 & A 6, S 1 \\
VTI & \dataset{RivkinAkhundov1962:rho} & 633--693 K; 4.9--37.3 MPa & 297 & A 293, C 1, S 3 \\
VTI & \dataset{RivkinAkhundov1963:rho} & 647--773 K; 4.67--58.9 MPa & 190 & A 190 \\
\bottomrule

\end{tabular}
\end{table}

\begin{table}[!htbp]
\caption{Continuation of Table~\ref{tab:status}.}\label{tab:status-2}
\footnotesize
\begin{tabular}{p{0.105\linewidth}p{0.445\linewidth}p{0.145\linewidth}rp{0.14\linewidth}}
\toprule
Laboratory & Data set & Range ($T$; $P$) & Values & Assessment \\
\midrule
% generated by h2o_db/_local/tools/review/review_assessments.py from review_assessments.csv; do not edit
% part 2 (split_status_rows.py)
VTI & \dataset{Rivkin1964:psat} & 646--647 K & 18 & A 13, D 5 \\
VTI & \dataset{Rivkin1964:rho} & 646--662 K; 21.8--27.2 MPa & 121 & A 108, S 13 \\
VTI & \dataset{RivkinTroyanovskaya1964:psat} & 643--647 K & 10 & A 8, S 2 \\
VTI & \dataset{RivkinTroyanovskaya1964:rho} & 633--660 K; 9.01--33.5 MPa & 316 & A 261, C 10, S 44, W 1 \\
VTI & \dataset{Rivkin1966:rho} & 645--648 K; 14.6--23.6 MPa & 106 & A 105, C 1 \\
MEI & \dataset{Sheindlin1954:cp} & 467--934 K; 29.4--49 MPa & 240 & C 240 \\
MEI & \dataset{RasskazovSheindlin1957:cp} & 556--959 K; 29.4--49 MPa & 317 & C 304, S 13 \\
MEI & \dataset{VukalovichSheindlinRasskazov1958:cp} & 553--973 K; 53.9--68.6 MPa & 116 & C 116 \\
MEI & \dataset{Vukalovich1958:H} & 720--823 K; 19.6--39.7 MPa & 48 & W 48 \\
MEI & \dataset{VukalovichZubarevPrusakov1962:H} & 672--887 K; 18.9--54 MPa & 515 & A 460, D 55 \\
MEI & \dataset{Vukalovich1963:H} & 673--987 K; 2.43--51.6 MPa & 447 & A 398, C 1, D 48 \\
MEI & \dataset{SheindlinSychevKhilalGorbunova1963:H} & 462--671 K; 19.6--49.0 MPa & 20 & A 19, W 1 \\
MEI & \dataset{SheindlinGorbunova1964:H} & 618--734 K; 19.6--50 MPa & 72 & A 55, D 17 \\
MEI & \dataset{KirillinRumyantsev1953:rho} & 571--923 K; 5.68--51.4 MPa & 269 & C 268, S 1 \\
MEI & \dataset{KirillinZubarev1955:rho} & 648--773 K; 7.49--93.4 MPa & 133 & A 62, C 68, W 3 \\
MEI & \dataset{KirillinUlybin1958:rho} & 642--683 K; 10.1--48.4 MPa & 29 & C 27, S 2 \\
MEI & \dataset{KirillinUlybin1959a:rho} & 873--923 K; 6.95--49.6 MPa & 27 & A 27 \\
\bottomrule

\end{tabular}
\end{table}

\begin{table}[!htbp]
\caption{Continuation of Table~\ref{tab:status}.}\label{tab:status-3}
\footnotesize
\begin{tabular}{p{0.105\linewidth}p{0.445\linewidth}p{0.145\linewidth}rp{0.14\linewidth}}
\toprule
Laboratory & Data set & Range ($T$; $P$) & Values & Assessment \\
\midrule
% generated by h2o_db/_local/tools/review/review_assessments.py from review_assessments.csv; do not edit
% part 3 (split_status_rows.py)
MEI & \dataset{KirillinUlybin1959c:rho} & 661--893 K; 13.1--70.3 MPa & 80 & A 78, C 2 \\
MEI & \dataset{VukalovichZubarevAleksandrovKalinin1959:rho} & 323--573 K; 2.50--121 MPa & 77 & A 76, C 1 \\
MEI & \dataset{Vukalovich1961:rho} & 673--924 K; 4.62--118 MPa & 175 & A 175 \\
MEI & \dataset{Vukalovich1962:rho} & 972--1174 K; 4.6--118 MPa & 147 & A 147 \\
MEI & \dataset{Vukalovich1967:B2} & 353--1174 K & 18 & D 18 \\
MEI & \dataset{Vukalovich1967:C3} & 523--1174 K & 14 & D 14 \\
MEI & \dataset{Zubarev1977a:rho} & 673--873 K; 29.4--200 MPa & 58 & A 58 \\
MEI & \dataset{Zubarev1977b:rho} & 924--1123 K; 29.5--200 MPa & 54 & A 54 \\
MEI & \dataset{TsederbergAleksandrovKhasanshin1972:rho} & 393--423 K; 4.03--97.8 MPa & 15 & A 15 \\
MEI & \dataset{Alexandrov1976a:rho} & 264--278 K; 4.88--101 MPa & 61 & A 61 \\
MEI & \dataset{AlexandrovLarkin1974:rho} & 423--653 K; 3.55--101 MPa & 96 & W 96 \\
MEI & \dataset{Alexandrov1976b:rho} & 423--653 K; 3.55--101 MPa & 96 & A 6, C 90 \\
MEI & \dataset{AlexandrovLarkin1976:w} & 270--647 K; 0.094--70.7 MPa & 195 & A 190, S 5 \\
MEI & \dataset{AlexandrovKochetov1979a:w} & 266--423 K; 5.98--99.1 MPa & 60 & A 60 \\
MEI & \dataset{AlexandrovKochetov1980:w} & 473--673 K; 40.3--99.1 MPa & 37 & A 30, C 7 \\
\bottomrule

\end{tabular}
\end{table}

\begin{table}[!htbp]
\caption{Soviet data sets reviewed here: the other laboratories (continuation of Table~\ref{tab:status}).}\label{tab:status2}
\footnotesize
\begin{tabular}{p{0.105\linewidth}p{0.445\linewidth}p{0.145\linewidth}rp{0.14\linewidth}}
\toprule
Laboratory & Data set & Range ($T$; $P$) & Values & Assessment \\
\midrule
% generated by h2o_db/_local/tools/review/review_assessments.py from review_assessments.csv; do not edit
% part 4 (split_status_rows.py)
Dagestan & \dataset{AmirkhanovKerimov1962:cv} & 573--643 K & 10 & C 10 \\
Dagestan & \dataset{Kerimov1968:cv} & 571--723 K & 210 & C 166, S 44 \\
Dagestan & \dataset{Amirkhanov1969:cv} & 287--1075 K & 1030 & C 1014, S 16 \\
Dagestan & \dataset{Amirkhanov1969:cv_sat} & 293--647 K & 108 & D 108 \\
Dagestan & \dataset{KerimovAlieva1975:cv} & 523--873 K & 315 & A 1, C 310, S 4 \\
Baku & \dataset{Mamedov1979:w} & 273--623 K; 5.09--70.6 MPa & 83 & D 83 \\
Ural & \dataset{ChukanovSkripov1971:rho} & 412--504 K; 0.063--4.02 MPa & 179 & A 179 \\
Ural & \dataset{Evstefeev1977:rho} & 508--571 K; 0.088--9.4 MPa & 56 & A 18, C 1, S 37 \\
Ural & \dataset{Evstefeev1978:w} & 433--563 K; 0.098--8.92 MPa & 56 & A 15, C 8, S 33 \\
Ural & \dataset{Evstefeev1979:w} & 423--573 K; 0.098--9.9 MPa & 53 & A 16, S 25, D 12 \\
Grozny & \dataset{Grigoryev1974:psat} & 448--643 K & 9 & A 1, C 8 \\
Grozny & \dataset{Grigoryev1974:rho} & 293--633 K; 1.6--83.4 MPa & 123 & A 80, C 30, S 13 \\
Taganrog & \dataset{ErokhinKalyanov1979:w} & 453--653 K; 0.99--49.5 MPa & 239 & A 14, C 6, S 219 \\
Taganrog & \dataset{ErokhinKalyanov1980:w} & 648--773 K; 1.96--51.8 MPa & 219 & A 46, C 173 \\
IPC AN & \dataset{Zheleznyi1969:rho} & 239--277 K; 0.101 MPa & 36 & D 36 \\
VNIIFTRI & \dataset{Borzunov1970:rho} & 308--338 K; 0.1--905 MPa & 48 & D 48 \\
VNIIFTRI & \dataset{Borzunov1974:rho} & 293--338 K; 0.1--905 MPa & 67 & A 44, C 23 \\
--- & \dataset{Anisimov1972:cp} & 266--304 K; 0.101 MPa & 59 & C 59 \\
--- & \dataset{NovikovAvdonin1968:w} & 423--603 K; 0.21--9.87 MPa & 99 & A 90, D 9 \\
--- & \dataset{NovikovAvdonin1968:w_sat_v} & 273--583 K & 50 & A 50 \\
--- & \dataset{Stasenko1984:dTdP_S} & 295--495 K; 10--20 MPa & 12 & A 10, C 2 \\
Shock & \dataset{Podurets1972:hugoniot} & 1425 GPa (print) & 1 & A 1 \\
Shock & \dataset{Volkov1980:hugoniot} & 94--95 GPa & 2 & A 2 \\
\bottomrule

\end{tabular}
\end{table}

\clearpage
\section{Cited work not considered for reference use}
\label{app:notused}

The following papers are cited by the sources reviewed here but are not candidates for
reference-level evaluation. They are listed for completeness.
\begin{itemize}
\item \emph{Superseded.} Timrot, Vargaftik and Rivkin, \emph{Izvestiya VTI} 1948,
No.~4 (\cp\ of steam), superseded by the VTI program from 1956.
\item \emph{The Dagestan \cv\ line (comparison only).} Amirkhanov and Kerimov,
\emph{Teploenergetika} 1957, No.~9, with a German summary in
\emph{Brennstoff--W\"arme--Kraft} 10, 346 (1958); \emph{Teploenergetika} 1962, No.~6;
and \emph{Teploenergetika} 1963, Nos.~8 and 9 (method). Kerimov, thesis, Azneftekhim,
Baku (1964), whose values are carried by the 1969 monograph.
\item \emph{Method for relative data.} Zheleznyi, \emph{Zh. Fiz. Khim.} 42 (1968).
\item \emph{Derived tables and duplicate publications.} The smoothed MEI \cp\ tables of
Vukalovich, Dzampov, Rasskazov and Remizov (1961); the saturation \cp\ tables of
Sheindlin, Shpil'rain and Sychev (1958--1960); the \emph{Doklady} and
\emph{Brennstoff--W\"arme--Kraft} versions of Rasskazov and
Sheindlin\cite{RasskazovSheindlin1957}; and the sound-speed equation of Aleksandrov,
Larkin, Matveev and Ershova, \emph{Izv. Vyssh. Uchebn. Zaved. Energetika} 1977, No.~11.
\end{itemize}

\clearpage   % all tables and figures are placed before the reference list
\bibliography{soviet_water_review}

\end{document}